\pdfoutput=1
\documentclass[11pt]{article}
\usepackage[letterpaper,left=1.15in,right=1.15in,top=1in,bottom=1.1in,marginparwidth=0.8in,marginparsep=0.12in]{geometry}
\usepackage{amsmath,amssymb}
\usepackage{mathrsfs}
\usepackage[T1]{fontenc}
\usepackage{lmodern}
\newcommand{\sbseries}{\bfseries}
\usepackage{xcolor}
\definecolor{ctrlf}{RGB}{0,0,0}
\definecolor{greytext}{RGB}{125,125,125}
\usepackage{tikz}
\usetikzlibrary{arrows.meta,positioning}
\usepackage{booktabs,tabularx,array}
\usepackage{enumitem}
\usepackage{titlesec}
\usepackage{fancyhdr}
\usepackage{microtype}
\usepackage[hidelinks]{hyperref}
\hypersetup{pdftitle={Causal inference from a single random person-place network},pdfauthor={Keletso Makofane}}

\titleformat{\section}{\normalfont\bfseries\Large}{\thesection}{1em}{}
\titlespacing*{\section}{0pt}{2.2em}{0.8em}
\titleformat{\subsection}{\normalfont\bfseries\large}{\thesubsection}{1em}{}
\titlespacing*{\subsection}{0pt}{1.6em}{0.5em}
\titleformat{\subsubsection}[runin]{\normalfont\bfseries}{}{0pt}{}[.]

\newcounter{defn}
\renewcommand{\thedefn}{A.\arabic{defn}}
\newenvironment{definition}[1]{%
  \par\addvspace{1.3em}\refstepcounter{defn}%
  \noindent{\small\bfseries\color{ctrlf}DEFINITION \thedefn}\par\nopagebreak\vspace{0.1em}%
  \noindent{\sbseries #1}\par\nopagebreak\vspace{0.15em}}{\par}

\newcounter{remark}
\newenvironment{result}[3]{
  \par\addvspace{1.3em}\refstepcounter{#2}%
  \noindent{\small\bfseries\color{ctrlf}#1 \csname the#2\endcsname}\quad{\small\sbseries #3}\par\nopagebreak\vspace{0.15em}%
  \itshape}{\par}
\newenvironment{proposition}[1]{\begin{result}{PROPOSITION}{prop}{#1}}{\end{result}}
\newenvironment{theorem}[1]{\begin{result}{THEOREM}{thm}{#1}}{\end{result}}
\newenvironment{proof}{\par\noindent\textit{Proof.}\ }{\hfill$\square$\par}
\renewcommand{\theremark}{A.\arabic{remark}}

\setlist[itemize]{label={\textbullet},leftmargin=1.4em,itemsep=0.25em,topsep=0.3em}
\setlist[enumerate]{leftmargin=1.6em,itemsep=0.25em,topsep=0.3em}

\newcommand{\V}{\mathbf{V}}
\newcommand{\U}{\mathbf{U}}
\newcommand{\X}{\mathbf{X}}
\newcommand{\Y}{\mathbf{Y}}
\newcommand{\E}{\mathbf{E}}
\newcommand{\x}{\mathbf{x}}
\newcommand{\M}{\mathcal{M}}
\newcommand{\Pa}{\mathbf{Pa}}
\newcommand{\pa}{\mathbf{pa}}
\newcommand{\cO}{\mathscr{O}}
\newcommand{\cN}{\mathcal{N}}
\newcommand{\cP}{\mathcal{P}}
\newcommand{\cQ}{\mathcal{Q}}
\newcommand{\cT}{\mathcal{T}}
\newcommand{\cG}{\mathcal{G}}
\newcommand{\cH}{\mathcal{H}}
\newcommand{\R}{\mathbb{R}}
\newcommand{\bpsi}{\boldsymbol{\psi}}
\newcommand{\bPsi}{\boldsymbol{\Psi}}
\newcommand{\eqd}{\overset{d}{=}}
\newcommand{\ms}[1]{\{\!\!\{#1\}\!\!\}}
\newcommand{\1}{\mathbf{1}}
\newcommand{\Rg}{\mathcal{R}}
\begin{document}
\thispagestyle{fancy}

{\fontsize{20}{25}\selectfont\bfseries Causal inference from a single\\ random person--place network\par}

\vspace{1.2em}
Keletso Makofane\\
{\color{greytext}Ctrl+F, LLC, New York, NY, USA\\
28 December 2026\par}

\vspace{1.4em}
\begin{center}\begin{minipage}{0.88\textwidth}\small
\textbf{Abstract.} Public health interventions often act on a dynamic, interconnected network of people and places. A place-based vaccination campaign changes the vaccination status of the people connected to its places; a smoking cessation program may reduce second-hand smoke where its participants congregate. Such interventions change not only the characteristics of people and places but also how people connect to places, and so the network through which their effects travel. We study causal inference in this setting from a single realization of a random person--place network. Extending Robins's finest fully randomized causally interpretable structured tree graphs, we define a nested sequence of causal models, which we call Social and Spatial Network Analysis with Causal Interpretation (SSNAC), in which covariates respond to bounded summaries of their neighbors' values, and ties respond to bounded summaries of persons, places and their relationships. Under each model and positivity, the mean outcome under a regime that sets covariates is identified by a g-formula. Estimation pools the units whose equations receive the same inputs. When each person's ties form jointly, one realization can estimate the effects of regimes on covariates of persons, and of regimes on covariates of places that preserve the distribution of place summaries. When each tie forms separately, it can also estimate the effects of other regimes on covariates of places.

\end{minipage}\end{center}

\section{Background}\label{sec:intro}

Public health interventions often act on a dynamic, interconnected network of people and places. A place-based vaccination campaign affects the vaccination status of the people connected to the places where it runs. A person-level behavioral intervention, such as smoking cessation, may reduce second-hand smoke in the places where the targeted individuals congregate. Both kinds of intervention may affect not only the characteristics of the people and places in question but also how people connect to places. The intervention then changes the person--place network through which its own effects travel. Estimating its effects requires a model of how the network forms, though the data for such a model are rarely more than one observed network. The MPX NYC study, which collected anonymous reports of the places that participants attended during the 2022 mpox outbreak in New York City, is one example (Makofane 2026).

This article develops causal inference for that setting: from a single realization of a random person--place network, with effects defined by regimes that set covariates of persons or of places, and with ties that may respond to those regimes. It extends Robins's (1986) finest fully randomized causally interpretable structured tree graph (FFRCISTG), with its independence assumption stated in single-world form, single-world independence (Richardson and Robins 2013), from independent units to units connected by known, random and person--place networks. Units affect one another through exposure mappings (Aronow and Samii 2017), and the formation of the network is part of the causal process. Ties respond to the past through relational mappings, which select the variables that each tie reads, as exposure mappings do for covariates.

The article makes five contributions.

\begin{enumerate}
\item It models network formation as part of the causal process. Ties are given by equations of their own, relational equations. Covariates and ties enter one nonparametric structural equation model, so that regimes on covariates propagate to the network. Covariates and network ties are both included in the study vector $\V$.
\item It states single-world independence on a partition of $\V$. A single variable may then be a sub-vector, such as a whole graph or a person's ties to the places, whose elements' errors have an unrestricted joint law. Robins's formulation is the special case of the partition into singletons.
\item It defines a nested sequence of causal models that extend the FFRCISTG to known networks (the NFFRCISTG), to random networks (the RNFFRCISTG), to bipartite person--place networks in which each person's ties form jointly (the BRNFFRCISTG), and to bipartite person--place networks in which each tie forms separately (the DBRNFFRCISTG). We call this collection of models SSNAC, for Social and Spatial Network Analysis with Causal Interpretation. The models differ in their assumptions on the exposure and relational mappings, and in the partition of $\V$ over which single-world independence holds.
\item Under each model and positivity, it identifies the mean outcome over a set of units under a static regime that sets covariates, by a g-formula (Theorems~1--3).
\item It characterizes what one realization can estimate under each model. Under the RNFFRCISTG, effects are estimable given the realized network when ties do not respond to covariates. Under the BRNFFRCISTG, regimes that set covariates of persons are estimable, and regimes that set covariates of places are estimable only when they preserve the distribution of place summaries. Under the DBRNFFRCISTG, other regimes on covariates of places are estimable as well. Time homogeneity, which assumes that the same equations govern every period of repeated measures, relaxes the conditions under which effects can be estimated: positivity need hold only across periods, not within each.
\end{enumerate}

Section~\ref{sec:setting} sets out the data and the template shared by the models. Sections~\ref{sec:networks}--\ref{sec:bipartite} define the models for known, random and person--place networks, and Section~\ref{sec:time} defines time homogeneity. Section~\ref{sec:id} gives the identification results, and Section~\ref{sec:est} the estimators. Section~\ref{sec:discussion} states the limitations and open problems. Appendix~A states every definition in full, in the order in which the models are built.

\section{Data and causal models}\label{sec:setting}

\subsection{A single realization}

Classical causal inference treats the data as independent and identically distributed (i.i.d.) draws from a common law, one for each unit. Two properties are at work: first, independence rules out the possibility that one unit's treatment affects another unit's outcome; second, a shared data-generating mechanism is what makes the draws comparable, so that they can be pooled. Pooling does not require independence outright: it requires a shared mechanism together with independence given the past. We keep the shared mechanism, relax independence to independence given the past, and treat the data as a single realization of a random vector, the study vector $\V$.

An observational unit is a sub-vector $\cO_i$ of $\V$, disjoint from every other (Definition~\ref{def:unit}): for instance, all measurements taken on one person. Two variables are equivalent when they belong to different units and represent the same construct (Definition~\ref{def:equiv}), and the vector of all mutually equivalent variables is a covariate (Definition~\ref{def:covariate}). $\V$ may then be arranged as a matrix whose rows are observational units and whose columns are covariates. Units are indexed by $\cN=\{1,\dots,n\}$, so that $n$ is the number of units.

\textbf{Notation.} Bold type denotes a vector and normal type a scalar. Set notation is applied to vectors by treating a vector as the set of its elements. $\Rg(X)$ is the range of $X$, $\eqd$ denotes equality in distribution, $\1\{\cdot\}$ an indicator, and $\ms{\cdot}$ a multiset, a collection in which values may repeat and order does not matter. Bars denote histories: for a unit $i$, $\bar X_{k,i}=(X_{1i},\dots,X_{ki})$; for a whole covariate, $\bar\X_k=(\X_1,\dots,\X_k)$.

\subsection{The template}

Every model of SSNAC is built on one template, set out in full in Appendix~A. A nonparametric structural equation model (NPSEM) gives each variable as a deterministic function of its parents in a directed acyclic graph (DAG) $\cG$ and of its own error term, $V=f_V(\Pa(V),U_V)$, and places no restriction on the joint law of the errors (Definitions~\ref{def:dag}, \ref{def:npsem}). A block is a covariate or, in the models of Section~\ref{sec:random}, a graph generator: the random adjacency matrix of a network, whose entries, the relational variables, are the network's ties (Definition~\ref{def:block}). We fix a topological order in which the entries of each block are consecutive. A structural equation for the $k$th covariate of the $i$th unit reads the variables that precede it through an exposure mapping $g_{ik}$ (Aronow and Samii 2017; Definition~\ref{def:exposure}):
\[X_{ki}=f_{X_{ki}}\big(g_{ik}(\X_1,\dots,\X_{k-1},\X_{k,<i},\bpsi_{<ki}),\,U_{X_{ki}}\big),\]
where $\bpsi_{<ki}$ collects the relational variables, if any, that precede $X_{ki}$, and may include variables that belong to more than one graph generator. An intervention regime $\Gamma$ replaces the structural equations of some covariate entries, the intervened variables $\E$, with intervention equations that read only measured variables, and leaves every other equation unchanged; it is static when every intervention equation is a constant (Definitions~\ref{def:interveq}--\ref{def:intnpsem}). A causal model pairs an NPSEM with its interventional NPSEM, holding their errors equal (Definition~\ref{def:causal}). Counterfactual variables $V^{(\Gamma)}$ are obtained by sequential substitution, and consistency follows: on the event $\{\Pa(V)=\pa\}$, $V$ equals its one-step-ahead counterfactual $V^{(\pa)}=f_V(\pa,U_V)$.

Three assumptions are shared by all the models. \textbf{No contagion} (Definition~\ref{def:nocontagion}): no entry of a block is a parent of another entry of the same block, so the entries of a covariate, and the ties of a graph, act at the same time. \textbf{Identical structural distributions} (Definition~\ref{def:isd}): equivalent variables share a structural equation, compared through their exposure mappings, and their errors are identically distributed. \textbf{Single-world independence} (Definition~\ref{def:swi}) is stated on a partition $\mathscr{V}$ of $\V$ into single variables. In every model here, each covariate entry $X_{ki}$ is a single variable on its own with respect to $\mathscr{V}$, except the weights generators of Section~\ref{sec:bipartite}, whose entries are ties; only the ties of a network, the relational variables of Section~\ref{sec:random}, may be grouped:
\[\mathscr{V}=\big\{\{V\}:V\in\V\text{ not a relational variable}\big\}\cup\mathscr{V}_{\psi},\]
where the relational partition $\mathscr{V}_{\psi}$ partitions the ties, each group lying within one graph. Single-world independence requires the one-step-ahead counterfactuals of the single variables,
\[\big\{\mathbf{W}^{(\pa_{\mathbf{W}}(\mathbf{v}))}:\mathbf{W}\in\mathscr{V}\big\},\]
to be mutually independent for every value $\mathbf{v}$ of $\V$. Blocks and single variables play different roles: blocks fix the order of the variables and which of them act at the same time, and single variables fix which of them are independent. Because no entry of a block is a parent of another entry of the same block, merging the ties of each group into one node leaves a DAG, on which the condition is stated.

With no interference (Definition~\ref{def:nointerference}) and no relational variables, so that $\mathscr{V}$ is the partition into singletons, these assumptions define the FFRCISTG (Definition~\ref{def:ffrcistg}). Its units are i.i.d., and each follows Robins's FFRCISTG on its own variables: by single-world independence and consistency (Definitions~\ref{def:osa}--\ref{def:swi}), the law of $\V$ is the product of the laws of the one-step-ahead counterfactuals; with no contagion and no interference each factor belongs to one unit; and identical structural distributions make the units' factors the same. Robins's FFRCISTG is a model for the variables of one unit, with units drawn i.i.d., which is why we keep his name for this model. Each model in this article is therefore a causal model whose NPSEM satisfies single-world independence on a given partition of $\V$. The models that follow keep the template and differ in three respects: what a structural equation reads from other units, what a tie reads from the past, and the relational partition $\mathscr{V}_{\psi}$.

\section{Known networks}\label{sec:networks}

A network graph $(\cN,\psi)$ assigns a nonnegative weight $\psi(i,j)$ to each ordered pair of distinct units, the weight of $j$'s influence on $i$ (Definition~\ref{def:graph}). The neighborhood of $i$ is $\cN_i=\{j:\psi(i,j)>0\}$, and its network weights $\bPsi_i$ are the $i$th row of the adjacency matrix. A unit is affected by the others through summaries of their values, its network values. An exposure mapping $g_{ik}$ is separable if it reads the unit's own earlier values together with summaries of the earlier covariates on graphs in the set $\cH=\{\cG_1,\dots,\cG_T\}$ (Definition~\ref{def:separability}):
\[g_{ik}=\Big[X_{1i},\dots,X_{k-1,i},\ \big(g^{(s)}_{ti}(\X_t,\bpsi_s)\big)_{t<k,\ s\in S_t}\Big],\]
where each component function $g^{(s)}_{ti}$ summarizes covariate $\X_t$ on graph $\cG_s$, and a covariate may be summarized on several graphs, for instance on a person's contacts and on the places the person attends. A component function is positionally invariant if it depends on the neighbors only through their values and weights, as a multiset (Definition~\ref{def:posinv}):
\[g^{(s)}_{ti}(\X)=\gamma_{ts}\big(\ms{(X_j,\psi_s(i,j)):j\in\cN^{(s)}_i}\big),\]
where $\cN^{(s)}_i$ is the neighborhood of $i$ in $\cG_s$, with one summary function $\gamma_{ts}$ for every unit. It is bounded if it takes values in a finite set that does not depend on $n$ (Definition~\ref{def:bounded}); a count of neighbors with a given value is therefore bounded only if it is capped, and a proportion only if it is binned. An exposure mapping that is separable, with positionally invariant and bounded component functions, exhibits homogeneous network interference (Definition~\ref{def:hni}). With no contagion, identical structural distributions and single-world independence on singletons, homogeneous network interference defines the network FFRCISTG, or NFFRCISTG (Definition~\ref{def:nffrcistg}).

Under homogeneous network interference, a covariate entry $X_{ki}$ reads the other units only through its network values. Its inputs are then its own history and its history of network values, $(\bar X_{k-1,i},\bar g_{k-1,i})$, which we call its cell. Under identical structural distributions, the conditional law of $X_{ki}$ given its cell is the same for every unit; we call it the kernel of $\X_k$ (Section~\ref{sec:id}). The kernels are the quantities that pooling across units estimates.

Under the NFFRCISTG, the average treatment effect decomposes along the known network into an average direct effect, of a unit's own treatment with its neighbors' treatments held fixed, and an average spillover, or indirect, effect, of its neighbors' treatments with its own held fixed (Hudgens and Halloran 2008; Tchetgen Tchetgen et al.\ 2021).

\section{Random networks}\label{sec:random}

When the network is random, its formation is part of the causal process, and we model it with equations of its own. A random network NPSEM (RNNPSEM; Definition~\ref{def:rnnpsem}) has two kinds of equation: structural equations, one for each variable of each unit, and relational equations, one for each entry $\psi_t(i,j)$ of an adjacency matrix through which units influence one another. The matrix of relational variables that together form one graph is a graph generator $\bpsi_t$; a model may contain several, for instance one for each type of tie or each period.

A relational equation reads the variables that precede its graph generator through a relational mapping (Definition~\ref{def:relmap}):
\[\psi_t(i,j)=f_{\psi_t ij}\big(\eta_{t,ij}(\X_{<t},\bpsi_{<t}),\,U_{\psi_t ij}\big),\]
where $\X_{<t}$ and $\bpsi_{<t}$ are the covariates and graph generators that precede $\bpsi_t$. The RNNPSEM places no restriction on $\eta_{t,ij}$. The relational mapping is to a tie what the exposure mapping is to a covariate: it selects what the tie responds to, and it is where the assumptions about network formation are placed. By no contagion, no tie of $\bpsi_t$ reads another tie of the same generator; any dependence among them arises through their errors.

An exposure mapping in an RNNPSEM exhibits homogeneous random network interference if it exhibits homogeneous network interference with respect to the model's graph generators (Definition~\ref{def:hrni}). A unit's network values then depend on the realized graphs only through its neighbors and their weights. With no contagion, identical structural distributions, and single-world independence with the relational partition $\mathscr{V}_{\psi}=\{\bpsi_1,\dots,\bpsi_T\}$, so that each graph generator is one single variable with respect to $\mathscr{V}$, it defines the random network FFRCISTG, or RNFFRCISTG (Definition~\ref{def:rnffrcistg}). Each graph generator is one single variable with respect to $\mathscr{V}$, so the ties within it may depend on one another in any way, and its law given the past is unrestricted. Because a unit's neighbors are random, average direct and spillover effects are defined by regimes that set the treatment of every unit, and they are averaged over the networks the model generates.

\section{Person--place networks}\label{sec:bipartite}

\subsection{Joint formation of a person's ties}

A bipartite random network NPSEM (BRNNPSEM; Definition~\ref{def:brnnpsem}) has two classes of unit, persons $\cP$ and places $\cQ$, with $q=|\cQ|$ fixed, and graph generators whose ties run between the classes, with the same weight in each direction. The adjacency matrix is then determined by the persons' rows. A person's row $\bPsi_{ti}=[\psi_t(i,l)]_{l\in\cQ}$, the weights generator of person $i$ for $\bpsi_t$, is taken as a single variable with respect to $\mathscr{V}$, belonging to the person's own observational unit. Its exposure mapping is the vector of the relational mappings of its ties, $(\eta_{t,il})_{l\in\cQ}$.

Ties are read through the relational summaries, bounded summaries of the person, the place and the pair (Definition~\ref{def:relsum}):
\[c_{ti}=\kappa_t\big(\X_{<t,i},g_{<t,i}\big),\qquad c_{tl}=\kappa^{\cQ}_t\big(\X_{<t,l},g_{<t,l}\big),\qquad s_{t,il}=\sigma_t\big((\psi_{t'}(i,l))_{t'<t}\big),\]
where $\X_{<t,u}$ and $g_{<t,u}$ are unit $u$'s earlier covariates and network values, and $\kappa_t$, $\kappa^{\cQ}_t$ and $\sigma_t$ are the same for every person, place and pair and take values in finite sets that do not depend on $n$. A person's menu pairs each place's summary with the person's relationship to that place,
\[\mathbf{m}_{ti}=\big((c_{tl},\,s_{t,il})\big)_{l\in\cQ}.\]
Its place half, $(c_{tl})_{l\in\cQ}$, the place profile, is the same for every person. Under row locality (Definition~\ref{def:rowloc}), the decision about each place reads the person, that place, the pair and the rest of the person's menu, taken as a multiset, so that places enter through their summaries, not their labels:
\[\eta_{t,il}=\big[\,c_{ti},\ c_{tl},\ s_{t,il},\ \ms{(c_{tl'},\,s_{t,il'}):l'\neq l}\,\big],\qquad \bPsi_{ti}=f_{\bPsi_{ti}}\big(c_{ti},\mathbf{m}_{ti},\mathbf{U}_{ti}\big).\]
Identical relational distributions by rows (Definition~\ref{def:ird}) give every tie the same relational equation, $f_{\psi_t il}=f_{\psi,t}$, so that every person's weights generator has the same equation, $f_{\bPsi_{ti}}=f_{\bPsi,t}$, and they make the errors $\mathbf{U}_{ti}=(U_{\psi_t il})_{l\in\cQ}$ identically distributed across persons. A BRNNPSEM with row locality and identical relational distributions by rows, under the conditions of an RNFFRCISTG but with the relational partition $\mathscr{V}_{\psi}=\{\bPsi_{ti}\}$, so that each weights generator is one single variable with respect to $\mathscr{V}$, is a bipartite random network FFRCISTG, or BRNFFRCISTG (Definition~\ref{def:brnffrcistg}). The ties of a weights generator share its error, so a person's decisions about different places may be made jointly, including the number of places attended and the choice among them. The conditional law of a person's weights generator given $(c_{ti},\mathbf{m}_{ti})$ is then the same for every person; we call it the row kernel. The row kernel does not depend on which place carries which label: listing the places in another order lists the person's ties and the menu in that order and leaves their probability unchanged. The menu therefore enters the row kernel only through its count profile,
\[\mu_{ti}(c',s)=\sum_{l\in\cQ}\1\{c_{tl}=c',\ s_{t,il}=s\},\]
the number of places that carry each pair of place summary and relationship with the person.

\subsection{Separate formation of each tie}

Under dyad locality (Definition~\ref{def:dyadloc}), the decision about each place reads only the person, that place and the pair:
\[\eta_{t,il}=\big[\,c_{ti},\ c_{tl},\ s_{t,il}\,\big].\]
With identical relational distributions by dyads, which give every tie the same relational equation, $f_{\psi_t il}=f_{\psi,t}$, and identically distributed errors, and the relational partition into single dyads $D_{t,il}=\psi_t(i,l)$, so that every variable is a single variable on its own with respect to $\mathscr{V}$, it defines the dyadic BRNFFRCISTG, or DBRNFFRCISTG (Definitions~\ref{def:dyad}--\ref{def:dbrnffrcistg}). A person's decisions about different places are then made separately, each from the summaries of the person, the place and the pair. The conditional law of a dyad given $(c_{ti},c_{tl},s_{t,il})$ is the same for every dyad; we call it the dyad kernel.

\subsection{The sequence of models}

Table~1 summarizes the models, and Proposition~\ref{prop:nesting} shows that they are nested.

\begin{proposition}{Nesting}\label{prop:nesting}
Every FFRCISTG is an NFFRCISTG on the empty graph. Every NFFRCISTG is an RNFFRCISTG whose graph generators have degenerate laws. Every BRNFFRCISTG, with its weights generators regarded as the rows of its graph generators, is an RNFFRCISTG. Every DBRNFFRCISTG is a BRNFFRCISTG.
\end{proposition}
\begin{proof}
The first two statements follow from the definitions: on the empty graph every component function is constant, and a degenerate graph generator has a constant one-step-ahead counterfactual, independent of every other. For the third, the graph generator of a BRNNPSEM is the collection of the persons' weights generators, together with the places' rows, which they determine. Mutual independence of the weights generators' one-step-ahead counterfactuals, and their independence of the covariates', imply the independence of their collection from the covariates', so single-world independence with respect to the partition into weights generators implies it with respect to the partition into graph generators. Row locality and identical relational distributions by rows restrict the relational mappings and relational equations, which the RNFFRCISTG leaves unrestricted. For the fourth, dyad locality is row locality with the other places dropped; identical relational distributions by dyads, with the dyads' errors independent, imply identical relational distributions by rows; and the partition into dyads refines the partition into weights generators, so the same argument applies.
\end{proof}

Nesting does not determine estimability: the models differ in what one realization can estimate (Section~\ref{sec:est}). Figure~1 shows the sequence.

\begin{table}[!tbp]
\scriptsize\setlength{\tabcolsep}{4pt}\renewcommand{\arraystretch}{1.2}
\begin{tabularx}{\textwidth}{@{}>{\raggedright}p{0.15\textwidth}>{\raggedright}p{0.08\textwidth}>{\raggedright}p{0.14\textwidth}>{\raggedright}p{0.12\textwidth}>{\raggedright}X>{\raggedright\arraybackslash}p{0.2\textwidth}@{}}
\toprule
\textbf{Model} & \textbf{Network} & \textbf{A tie responds to} & \textbf{Single variables of $\mathscr{V}_{\psi}$} & \textbf{Estimable from one realization} & \textbf{Added by time homogeneity}\\
\midrule
FFRCISTG & none & --- & --- & regimes on unit covariates & ---\\
NFFRCISTG & known, fixed & --- & --- & regimes on unit covariates, with the network fixed & ---\\
RNFFRCISTG & random & anything in the past & graph generators & regimes on unit covariates, given the realized network, when ties respond to no covariate & regimes on unit covariates that change the network\\
BRNFFRCISTG & random, person--place & person, place, menu (row locality) & weights generators & regimes on person covariates, including those that change the network; regimes on place covariates that preserve the distribution of place summaries & other regimes on place covariates\\
DBRNFFRCISTG & random, person--place & person, place, pair (dyad locality) & single ties & regimes on person and place covariates, including those that change the network & ---\\
\bottomrule
\end{tabularx}
\par\vspace{0.4em}
{\footnotesize\color{greytext}\textbf{Table 1.} The sequence of models. Reading down, the NFFRCISTG and the RNFFRCISTG each enlarge the model above them, and the BRNFFRCISTG and the DBRNFFRCISTG each restrict the model above them (Proposition~\ref{prop:nesting}). In every model each variable other than a tie is a single variable on its own with respect to the partition $\mathscr{V}$ of single-world independence. The last column gives the regimes that time homogeneity (Section~\ref{sec:time}) adds; a dash means none.\par}
\end{table}

\begin{figure}[t]
\centering
\begin{tikzpicture}[x=1cm,y=1cm,every node/.style={font=\footnotesize,align=center}]
\draw[rounded corners=6pt] (0,0) rectangle (14,6.4);
\node[anchor=north] at (7,6.3) {\textbf{RNFFRCISTG}\\ graph generators are single variables of $\mathscr{V}$};
\draw[rounded corners=5pt,fill=greytext!8] (0.4,0.4) rectangle (5.4,5.0);
\node[anchor=north] at (2.9,4.9) {\textbf{NFFRCISTG}\\ network known and fixed};
\draw[rounded corners=4pt,fill=greytext!16] (0.9,0.8) rectangle (4.9,2.6);
\node at (2.9,1.7) {\textbf{FFRCISTG}\\ no network};
\draw[rounded corners=5pt,fill=ctrlf!6] (5.9,0.4) rectangle (13.6,5.0);
\node[anchor=north] at (9.75,4.9) {\textbf{BRNFFRCISTG}\\ row locality;\\ weights generators are single variables of $\mathscr{V}$};
\draw[rounded corners=4pt,fill=ctrlf!14] (6.5,0.8) rectangle (13.0,3.0);
\node at (9.75,1.9) {\textbf{DBRNFFRCISTG}\\ dyad locality;\\ dyads are single variables of $\mathscr{V}$};
\end{tikzpicture}
\par\vspace{0.4em}
{\footnotesize\color{greytext}\textbf{Figure 1.} The models nest (Proposition~\ref{prop:nesting}). A known bipartite network lies in both branches; the overlap is not drawn.\par}
\end{figure}

\section{Time homogeneity in repeated measures}\label{sec:time}

The models so far allow every covariate and every graph generator its own equation. When measurements repeat over periods, as in a panel survey or a surveillance system that returns to the same people, the same mechanism may be assumed to operate in every period.

Let the blocks be grouped into periods $p=1,\dots,P$. Each period holds one or more graph generators, collected in $\bpsi_p$, and covariates $\X_{p,1},\dots,\X_{p,C}$, one for each of $C$ constructs, so that $X_{p,c,i}$ is construct $c$ of unit $i$ in period $p$. We write $\bpsi_{p*}$ for any one graph generator of period $p$. Variables of the same construct in different periods are temporally equivalent (Definition~\ref{def:temporal}). A model is time-homogeneous with memory $L$ (Definition~\ref{def:timehom}) if, from period $L+1$ on, each construct has one structural equation, which reads the unit's own values and network values over the last $L$ periods through summaries that are the same in every period, with errors identically distributed across units and periods,
\[X_{p,c,i}=f_c\big(\kappa_c(H^{(L)}_{p,c,i}),\,U_{p,c,i}\big),\qquad U_{p,c,i}\eqd U_{p',c,j},\]
and if each graph generator $\bpsi_{p*}$ has bounded relational mappings and relational equations that read the last $L$ periods and are the same in every period, with errors identically distributed across periods for each single variable of the relational partition: by generator, by row or by dyad.

\section{Identification}\label{sec:id}

\subsection{Setting}

There are $n=|\cN|$ units. The covariates are $\X_1,\dots,\X_K\in\R^n$, categorical, with one entry per unit, each preceded by a graph generator $\bpsi_k\in\R^{n\times n}$, whose entry $\psi_k(i,j)$ is the weight of $j$'s influence on $i$ (Definition~\ref{def:graph}): $\bpsi_1,\X_1,\dots,\bpsi_K,\X_K$. Tie weights, like covariates, take finitely many values (in our examples, ties are binary), so the sums over networks below are finite. Histories are written with bars, as in the Notation, and $\bar\bpsi_k=(\bpsi_1,\dots,\bpsi_k)$. The network value $g_{ki}$ is the summary of $\X_k$ over unit $i$'s neighbors in $\bpsi_k$ (Definitions~\ref{def:separability}, \ref{def:posinv}); each covariate is summarized on one graph, $S_k=\{k\}$, and we drop the superscript $(k)$, with history $\bar g_{k,i}=(g_{1i},\dots,g_{ki})$; by boundedness (Definition~\ref{def:bounded}) it takes finitely many values. The pair $(\bar X_{k-1,i},\bar g_{k-1,i})$ is unit $i$'s cell for $\X_k$. Every unit in $\cN$ is observed, with its covariates and its ties. Figure~2 shows the structure.

\begin{figure}[h]
\centering
\begin{tikzpicture}[x=1cm,y=1cm,>={Stealth[length=2mm]},every node/.style={inner sep=2pt}]
\node (p1) at (0,2.2) {$\bpsi_1$};
\node (p2) at (6,2.2) {$\bpsi_2$};
\node (x1i) at (0,1.1) {$X_{1i}$};
\node (x1j) at (0,0) {$X_{1j}$};
\node[text=greytext] (g1i) at (3,1.1) {\small$g_{1i}$};
\node[text=greytext] (g1j) at (3,0) {\small$g_{1j}$};
\node (x2i) at (6,1.1) {$X_{2i}$};
\node (x2j) at (6,0) {$X_{2j}$};
\draw[->] (p1) -- (p2);
\draw[->,dashed,greytext] (p1) -- (g1i);
\draw[->,dashed,greytext] (p1) -- (g1j);
\draw[->,dashed,greytext] (x1i) -- (g1j);
\draw[->,dashed,greytext] (x1j) -- (g1i);
\draw[->] (g1i) -- (x2i);
\draw[->] (g1j) -- (x2j);
\draw[->] (x1i) to[out=35,in=145] (x2i);
\draw[->] (x1j) to[out=-30,in=-150] (x2j);
\end{tikzpicture}
\par\vspace{0.4em}
{\footnotesize\color{greytext}\textbf{Figure 2.} Two units, $i$ and $j$, over two periods. A graph generator precedes each covariate; network values (grey) are fixed functions of the covariates and the graph generator (dashed arrows); a covariate depends on its unit's own history and network values. The next graph generator may depend on the whole past; only the arrow from $\bpsi_1$ is drawn. There is no arrow between $X_{1i}$ and $X_{1j}$: no contagion (Definition~\ref{def:nocontagion}).\par}
\end{figure}

Under the models of this section, the conditional law of $X_{ki}$ given its own cell is the same for every unit (Proposition~\ref{prop:markov}, which rests on Definitions~\ref{def:isd} and \ref{def:hrni}). We call that common law a \textbf{kernel}:
\[h_k(x\mid\bar x,\bar g)=P\big(X_{ki}=x\mid \bar X_{k-1,i}=\bar x,\ \bar g_{k-1,i}=\bar g\big),\]
for every unit $i$ that reaches the cell $(\bar x,\bar g)$ with positive probability,
and the common laws $\ell_k$ of weights generators (Section~\ref{sec:id-brn}) and $\lambda_k$ of dyads (Section~\ref{sec:id-dbrn}) are kernels likewise. A kernel is defined at every cell that some unit reaches with positive probability.

A static regime $\Gamma$ sets $X_{ki}=x^*_{ki}$ for every pair $(k,i)$ in a set $\E$: some covariates, on some units. We identify $\E$ with the set of intervened variables $X_{ki}$, $(k,i)\in\E$ (Definition~\ref{def:regime}). The regime replaces only the equations of the intervened variables (Definitions~\ref{def:interveq}--\ref{def:intnpsem}); every other structural and relational equation is the same under $\Gamma$ as in the observed world. The outcome is one of the covariates, $\Y=\X_r$ for some $r\le K$, and the target is the mean of its counterfactual values over a set of units $\cT\subseteq\cN$ whose outcomes are not intervened variables, $(r,j)\notin\E$ for $j\in\cT$:
\[\theta(\Gamma)=\frac{1}{|\cT|}\sum_{j\in\cT}E\big[Y_j^{(\Gamma)}\big].\]

\textbf{Positivity} is a condition on the inputs of the structural and relational equations: every value of an equation's inputs that the regime can produce must also occur in the observed law. Because the equation is shared, it is enough that some variable sharing it has each value, not the same variable. For a variable $V$ that is not an intervened variable, write $Z_V$ for its inputs, $Z^{(\Gamma)}_V$ for its inputs under $\Gamma$, and $[V]$ for the variables that share its equation: $V$ and the variables equivalent to it (Definition~\ref{def:equiv}) and, under time homogeneity (Section~\ref{sec:time}), the variables temporally equivalent to these in periods after the first $L$ (Definition~\ref{def:temporal}). Let $n_{[V]}(z)$ be the number of variables in $[V]$ whose inputs are $z$, and $n^{(\Gamma)}_{[V]}(z)$ the number of those that are not intervened variables and whose inputs under $\Gamma$ are $z$. Positivity requires, for every such $V$ and every value $z$,
\[P\big(n^{(\Gamma)}_{[V]}(z)>0\big)>0\ \Longrightarrow\ P\big(n_{[V]}(z)>0\big)>0.\]
For a covariate $X_{ki}$ the inputs are its cell $(\bar x,\bar g)$, its history of covariate and network values, and $[X_{ki}]$ holds the entries of $\X_k$ for every unit. For the graph generator of Section~\ref{sec:id-rn} the inputs are the values of its relational mappings, $\boldsymbol\eta_k=(\eta_{k,ij})_{i\neq j}$ (Definition~\ref{def:relmap}), not the past ties themselves, and no other variable shares its equation. In the bipartite models $z$ is a combination of summaries, $(c_{ki},\mu_{ki})$ for a weights generator in Section~\ref{sec:id-brn} and $(c_{ki},c_{kl},s_{k,il})$ for a dyad in Section~\ref{sec:id-dbrn}, and only the counts of these combinations enter, not the individual ties.

\subsection{Random networks}\label{sec:id-rn}

\begin{proposition}{Markov factorization}\label{prop:markov}
Under the RNFFRCISTG, the law factorizes into one kernel per covariate, common to all units, and the laws of the graph generators:
\[P(\V)=\prod_{k=1}^{K}\Big[\prod_{i\in\cN}h_k\big(X_{ki}\mid\bar X_{k-1,i},\bar g_{k-1,i}\big)\Big]\,P\big(\bpsi_k\mid\bar\X_{k-1},\bar\bpsi_{k-1}\big).\]
\end{proposition}
\begin{proof}
(i) Single-world independence (Definition~\ref{def:swi}), with each graph generator a single variable with respect to $\mathscr{V}$ (Definition~\ref{def:rnffrcistg}), implies that the law of $\V$ is Markov with respect to the DAG in which each $\bpsi_k$ is one node (Robins 1986; Richardson and Robins 2013): it is the product, over its variables, of each variable's law given its parents, with one factor for each $\bpsi_k$. Indeed, at every $\mathbf{v}$, consistency (Definition~\ref{def:osa}) gives $\{\V=\mathbf{v}\}=\bigcap_{V}\{V^{(\pa_V(\mathbf{v}))}=v_V\}$, and Definition~\ref{def:swi} makes the probability of this intersection a product.

(ii) No contagion (Definition~\ref{def:nocontagion}) says that no entry $X_{kj}$, $j\neq i$, of a covariate is a parent of $X_{ki}$. The parents of $X_{ki}$ therefore all precede $\X_k$, and the law of $\X_k$ given the past is a product over units.

(iii) Homogeneous random network interference (Definitions~\ref{def:separability}--\ref{def:bounded}, \ref{def:hrni}) says that $X_{ki}=f_k(\bar X_{k-1,i},\bar g_{k-1,i},U_{X_{ki}})$, with the same summary functions for every unit. Its law given its parents therefore depends on them only through its cell, and so equals its law given its cell.

(iv) Identical structural distributions (Definition~\ref{def:isd}) make that law the same function of the cell for every unit: the kernel $h_k$.
\end{proof}

\begin{theorem}{g-formula for the RNFFRCISTG}
Under the RNFFRCISTG and positivity, $\theta(\Gamma)$ is identified:
\begin{align*}\theta(\Gamma)&=\frac{1}{|\cT|}\sum_{j\in\cT}\ \sum_{\x,\bpsi:\ \x_\E=\x^*} y_j\prod_{(k,i)\notin\E}h_k\big(x_{ki}\mid\bar x_{k-1,i},\bar g_{k-1,i}\big)\\&\qquad\times\prod_{k=1}^{K}P\big(\bpsi_k\mid\bar\x_{k-1},\bar\bpsi_{k-1}\big),\end{align*}
{\upshape with each $g_{ki}$ computed from $\x$ on $\bpsi$, and $y_j=x_{rj}$.}
\end{theorem}
\begin{proof}
Fix $j\in\cT$. Write $\mathbf{H}_k^{(\Gamma)}=(\bpsi_1^{(\Gamma)},\X_1^{(\Gamma)},\dots,\bpsi_{k-1}^{(\Gamma)},\X_{k-1}^{(\Gamma)})$ for the counterfactual history before period $k$, in which each intervened variable takes its assigned value $x^*_{ki}$ (Definition~\ref{def:causal}), and $\mathbf{h}_k$ for a value of it.

(i) Iterated expectations. Conditioning in causal order on the counterfactual history, over the values $(\x,\bpsi)$ with $\x_\E=\x^*$ to which $\Gamma$ gives positive probability,
\begin{align*}E\big[Y_j^{(\Gamma)}\big]=\sum_{\x,\bpsi}y_j\prod_{k=1}^{K}&P\big(\bpsi_k^{(\Gamma)}=\bpsi_k\mid\mathbf{H}_k^{(\Gamma)}=\mathbf{h}_k\big)\\ \times\ &P\big(\X_k^{(\Gamma)}=\x_k\mid\mathbf{H}_k^{(\Gamma)}=\mathbf{h}_k,\ \bpsi_k^{(\Gamma)}=\bpsi_k\big).\end{align*}

(ii) Single-world independence. Let $\mathbf{v}$ be the value of $\V$ given by $(\x,\bpsi)$. By sequential substitution (Definition~\ref{def:causal}), each variable that is not intervened equals its one-step-ahead counterfactual at the counterfactual values of its parents; on the conditioning event those values are $\pa_V(\mathbf{v})$, and each intervened variable equals $x^*_{ki}$. The conditioning event is therefore $\bigcap_V\{V^{(\pa_V(\mathbf{v}))}=v_V\}$, over the variables of the history that are not intervened. These one-step-ahead counterfactuals and those of period $k$ all belong to the single world $\mathbf{v}$, so by single-world independence (Definition~\ref{def:swi}) the event is independent of the period-$k$ counterfactuals, which are mutually independent. With no contagion (Definition~\ref{def:nocontagion}), the parents of each $X_{ki}$ lie in the history and $\bpsi_k$, so
\begin{align*}P\big(\X_k^{(\Gamma)}=\x_k\mid\cdot\big)&=\prod_{(k,i)\in\E}\1\{x_{ki}=x^*_{ki}\}\prod_{(k,i)\notin\E}P\big(X_{ki}^{(\pa)}=x_{ki}\big),\\ P\big(\bpsi_k^{(\Gamma)}=\bpsi_k\mid\cdot\big)&=P\big(\bpsi_k^{(\pa)}=\bpsi_k\big),\end{align*}
with $\pa=\pa_V(\mathbf{v})$ for each variable.

(iii) Equal distributions. $X_{ki}^{(\pa)}=f_k(\bar x_{k-1,i},\bar g_{k-1,i},U_{X_{ki}})$ reads $\pa$ only through the cell (Definition~\ref{def:hrni}), and every unit has the same structural equation and error distribution (Definition~\ref{def:isd}). So $P(X_{ki}^{(\pa)}=x)$ is one function of the cell, the same for every unit.

(iv) From the counterfactual law to the observed law. Step (iii) leaves $P(X_{ki}^{(\pa)}=x)$, a law of a counterfactual, which we now equate with an observed conditional law in three steps. \emph{Some variable is observed in the cell:} the cell $(\bar x_{k-1,i},\bar g_{k-1,i})$ of $X_{ki}$ at $\mathbf{v}$ arises under $\Gamma$ with positive probability, so by positivity some $X_{ki'}\in[X_{ki}]$ has, with positive probability, parents $\pa'$ with the same cell. \emph{Its observed law is its counterfactual law:} by consistency (Definition~\ref{def:osa}), $X_{ki'}=X_{ki'}^{(\pa')}$ on $\{\Pa(X_{ki'})=\pa'\}$, and that event is built from one-step-ahead counterfactuals of other variables in the same world, so by single-world independence (Definition~\ref{def:swi}) it is independent of $X_{ki'}^{(\pa')}$; hence $P(X_{ki'}=x\mid\Pa(X_{ki'})=\pa')=P(X_{ki'}^{(\pa')}=x)$. \emph{The two variables share the law:} both cells are the same, so by (iii) $P(X_{ki}^{(\pa)}=x)=P(X_{ki'}^{(\pa')}=x)$. Together,
\[P\big(X_{ki}^{(\pa)}=x\big)=P\big(X_{ki'}=x\mid\Pa(X_{ki'})=\pa'\big)=h_k\big(x\mid\bar x_{k-1,i},\bar g_{k-1,i}\big),\]
the last equality by Proposition~\ref{prop:markov}. The same argument gives $P(\bpsi_k^{(\pa)}=\bpsi_k)=P(\bpsi_k\mid\bar\x_{k-1},\bar\bpsi_{k-1})$, with positivity for the generator giving its inputs positive probability in the observed law.

(v) Substituting (ii)--(iv) in (i) gives the inner sum of the statement; averaging over $\cT$ gives $\theta(\Gamma)$.
\end{proof}

The proof of Theorem~1 is the g-formula argument of Robins (1986), as in Hern\'an and Robins (2020, ch.~21), run in the counterfactual world: iterated expectations over the counterfactual history, single-world independence to replace each counterfactual conditional law by the law of a one-step-ahead counterfactual (Richardson and Robins 2013), and consistency to identify it from the observed law. Section~\ref{sec:discussion} discusses the assumption on which Theorem~1 rests.

\subsection{Person--place networks with joint tie formation}\label{sec:id-brn}

Under the BRNFFRCISTG (Definition~\ref{def:brnffrcistg}), each person's weights generator $\bPsi_{ki}\in\R^{|\cQ|}$ of $\bpsi_k$, their ties to the places, is a single variable with respect to $\mathscr{V}$, belonging to their own observational unit, and single-world independence makes the weights generators independent given the past. By row locality (Definition~\ref{def:rowloc}), a person's weights generator reads the past only through the person summary and the menu of Definition~\ref{def:relsum}, here with $t=k$,
\[c_{ki}=\kappa_k\big(\bar X_{k-1,i},\bar g_{k-1,i}\big),\qquad \mathbf{m}_{ki}=\big((c_{kl},\,s_{k,il})\big)_{l\in\cQ},\]
each with finitely many values. Identical relational distributions by rows (Definition~\ref{def:ird}) give every person the same row kernel $\ell_k(\cdot\mid c_{ki},\mathbf{m}_{ki})$. The weights of the places are determined by those of the people (Definition~\ref{def:brnnpsem}). People and places have separate structural equations, so the kernels $h_k$ are taken separately for each class.

\begin{theorem}{g-formula for the BRNFFRCISTG}
Under the BRNFFRCISTG and positivity, $\theta(\Gamma)$ is identified, with one row kernel per graph generator:
\begin{align*}\theta(\Gamma)&=\frac{1}{|\cT|}\sum_{j\in\cT}\ \sum_{\x,\bpsi:\ \x_\E=\x^*} y_j\prod_{(k,i)\notin\E}h_k\big(x_{ki}\mid\bar x_{k-1,i},\bar g_{k-1,i}\big)\\&\qquad\times\prod_{k=1}^{K}\prod_{i\in\cP}\ell_k\big(\psi_k(i,\cdot)\mid c_{ki},\mathbf{m}_{ki}\big),\end{align*}
{\upshape where $\psi_k(i,\cdot)$ is person $i$'s weights generator of $\bpsi_k$, and each $g_{ki}$, $c_{ki}$ and $\mathbf{m}_{ki}$ is computed from $\x$ and $\bpsi$.}
\end{theorem}
\begin{proof}
As for Theorem~1, applied to the DAG in which each person's weights generator, rather than each graph generator, is one node. In (ii), single-world independence makes the weights generators' one-step-ahead counterfactuals mutually independent and independent of the covariates', so the generator's factor splits into one factor per person. In (iii), row locality (Definition~\ref{def:rowloc}) makes each factor a function of $(c_{ki},\mathbf{m}_{ki})$, and identical relational distributions by rows (Definition~\ref{def:ird}) make it the same function for every person. In (iv), positivity on the cells $(c,\mu)$ identifies it as $\ell_k$, by the exchangeability in Definition~\ref{def:ird}. The places' weights add no factor, being determined by the people's (Definition~\ref{def:brnnpsem}).
\end{proof}

\subsection{Person--place networks with separate tie formation}\label{sec:id-dbrn}

Under the DBRNFFRCISTG (Definition~\ref{def:dbrnffrcistg}), each dyad $D_{k,il}$ is a single variable with respect to $\mathscr{V}$, and dyad locality (Definition~\ref{def:dyadloc}) gives it the summaries $c_{ki}$ of the person, $c_{kl}$ of the place and $s_{k,il}$ of the pair. Identical relational distributions by dyads (Definition~\ref{def:ird}) give every dyad the same dyad kernel $\lambda_k(\cdot\mid c_{ki},c_{kl},s_{k,il})$. The row kernel of Section~\ref{sec:id-brn} then factorizes over places,
\[\ell_k\big(\boldsymbol\psi\mid c_{ki},\mathbf{m}_{ki}\big)=\prod_{l\in\cQ}\lambda_k\big(\psi_l\mid c_{ki},c_{kl},s_{k,il}\big),\]
and Theorem~3 is Theorem~2 under this restriction.

\begin{theorem}{g-formula for the DBRNFFRCISTG}
Under the DBRNFFRCISTG (Definition~\ref{def:dbrnffrcistg}) and positivity, $\theta(\Gamma)$ is identified, with one dyad kernel per graph generator:
\begin{align*}\theta(\Gamma)&=\frac{1}{|\cT|}\sum_{j\in\cT}\ \sum_{\x,\bpsi:\ \x_\E=\x^*} y_j\prod_{(k,i)\notin\E}h_k\big(x_{ki}\mid\bar x_{k-1,i},\bar g_{k-1,i}\big)\\&\qquad\times\prod_{k=1}^{K}\prod_{i\in\cP}\prod_{l\in\cQ}\lambda_k\big(d_{k,il}\mid c_{ki},c_{kl},s_{k,il}\big),\end{align*}
{\upshape where $d_{k,il}=\psi_k(i,l)$, and each $g_{ki}$, $c_{ki}$, $c_{kl}$ and $s_{k,il}$ is computed from $\x$ and $\bpsi$.}
\end{theorem}
\begin{proof}
As for Theorem~2, with each dyad, rather than each weights generator, a single variable (Definition~\ref{def:dbrnffrcistg}): single-world independence makes the dyads' one-step-ahead counterfactuals mutually independent, so each weights generator's factor splits into one factor per place. Dyad locality (Definition~\ref{def:dyadloc}) makes each a function of $(c_{ki},c_{kl},s_{k,il})$, identical relational distributions by dyads (Definition~\ref{def:ird}) make it the same function for every dyad, and positivity on the cells $(c,c',s)$ identifies it as $\lambda_k$.
\end{proof}

\section{Estimation}\label{sec:est}

Table~2 collects the symbols used in this section.

\begin{table}[!htbp]
\centering
\footnotesize
\begin{tabularx}{\textwidth}{@{}p{0.17\textwidth}X@{}}
\toprule
Symbol & Meaning\\
\midrule
\multicolumn{2}{@{}l}{\emph{Regime and target}}\\
$\Gamma$ & The regime: the rule that sets some variables to chosen values.\\
$\E$, $\x^*$ & The variables the regime intervenes on, and the values it sets them to.\\
$\cT$ & The target units, over whose outcomes the mean is taken.\\
$\theta(\Gamma)$ & The mean outcome of the target units under the regime.\\
$\theta(\Gamma\mid\bpsi)$ & The mean outcome under the regime, given the realized network.\\
\multicolumn{2}{@{}l}{\emph{Covariates and networks}}\\
$X_{ki}$ & The value of the $k$th covariate for unit $i$; $\X_k$ collects it over all units.\\
$\bpsi_k$ & The $k$th graph generator, the network that is formed at step $k$.\\
$g_{ki}$ & The network value of $X_{ki}$: a bounded summary of the values of $i$'s neighbors.\\
$(\bar x,\bar g)$ & The cell of $X_{ki}$: the unit's earlier covariate values and earlier network values.\\
$h_k$ & The covariate kernel: the law of $X_{ki}$ given its cell, the same for every unit.\\
$\hat h_k$ & The estimate of $h_k$, the share of units in a cell that take each value.\\
$n_k(\bar x,\bar g)$ & The number of units whose cell for $\X_k$ is $(\bar x,\bar g)$.\\
\multicolumn{2}{@{}l}{\emph{Person--place networks}}\\
$\cP$, $\cQ$, $q$ & The persons, the places, and the number of places.\\
$\bPsi_{ki}$ & The weights generator of person $i$: the variable that holds the person's ties to every place, also called the row.\\
$D_{k,il}$ & The dyad: the tie between person $i$ and place $l$, $\psi_k(i,l)$.\\
$c_{ki}$ & The person summary: a bounded summary of the person's earlier covariates and network values.\\
$c_{kl}$ & The place summary: the same kind of summary for a place.\\
$s_{k,il}$ & The relationship of person $i$ to place $l$: a bounded summary of the pair's values in the earlier graph generators.\\
$(c_{kl})_{l\in\cQ}$ & The place profile: the summaries of all the places, which every person shares.\\
$\mathbf{m}_{ki}$ & The menu of person $i$: for every place, its summary paired with the person's relationship to it.\\
$\mu_{ki}$ & The count profile of the menu: for each place summary $c'$ and relationship $s$, the number of places that have both.\\
$\nu_{ki}$ & The joint count profile: the same count, split further by the person's tie value $d$ to each place.\\
$\ell_k$ & The row kernel: the law of a person's weights generator given the person summary and the menu, the same for every person.\\
$\rho_k$ & The law of the joint count profile given the person summary and the count profile, which determines the row kernel.\\
$n_k(c,\mu)$ & The number of persons whose person summary is $c$ and whose count profile is $\mu$.\\
$\lambda_k$ & The dyad kernel: the law of a dyad given the person summary, the place summary and the relationship, the same for every dyad.\\
\multicolumn{2}{@{}l}{\emph{Periods (Section~\ref{sec:est-time})}}\\
$P$, $L$ & The number of periods, and the memory: the number of earlier periods each equation reads.\\
$\bpsi_p$, $\bpsi_{p*}$ & The graph generators of period $p$, and any one of them.\\
$\boldsymbol\eta_{p*}$ & The array of the relational mappings of $\bpsi_{p*}$, one for each ordered pair of units.\\
$\lambda$ & The law of $\bpsi_{p*}$ given that array, the same in every period after the first $L$.\\
\bottomrule
\end{tabularx}
\par\vspace{0.4em}
{\footnotesize\color{greytext}\textbf{Table 2.} Symbols used in estimation (Section~\ref{sec:est}).}
\end{table}

\subsection{Random networks}\label{sec:est-rn}

The kernels are estimable from one realization; the laws of the graph generators are not. Conditionally on all variables that precede $\X_k$ in the causal order, its entries are independent, and each is a draw from $h_k$ at the unit's own cell (Proposition~1), so $h_k$ is estimated by pooled cell proportions,
\[\hat h_k(x\mid\bar x,\bar g)=\frac{\sum_{i\in\cN}\1\{X_{ki}=x,\ \bar X_{k-1,i}=\bar x,\ \bar g_{k-1,i}=\bar g\}}{\sum_{i\in\cN}\1\{\bar X_{k-1,i}=\bar x,\ \bar g_{k-1,i}=\bar g\}},\]
each consistent and asymptotically normal as its count $n_k(\bar x,\bar g)$, the number of units whose cell for $\X_k$ is $(\bar x,\bar g)$, grows: given the past, it is a proportion of independent draws from one law. Each graph generator, however, is a single variable with respect to $\mathscr{V}$, observed once. The g-formula needs its law $P(\bpsi_k=\bpsi\mid\bar\X_{k-1},\bar\bpsi_{k-1})$ only at the pasts the regime produces, and only for the networks the regime can produce there, but one realization gives one draw of the network at one past. Unless the regime reproduces that past, the law is identified but cannot be estimated.

If no graph generator has an intervened variable among its ancestors, sequential substitution gives $\bpsi_k^{(\Gamma)}=\bpsi_k$ for every $k$: the regime leaves the network at its realized value. We then target the mean outcome under the regime given the realized network,
\[\theta(\Gamma\mid\bpsi)=\frac{1}{|\cT|}\sum_{j\in\cT}E\big[Y_j^{(\Gamma)}\mid\bar\bpsi_K=\bpsi\big],\]
which sets no tie. When the graph generators do not depend on the covariates, $\bpsi$ depends only on their error terms, which are independent of the covariates' one-step-ahead counterfactuals (Definition~\ref{def:swi}). Conditioning on $\bpsi$ then leaves the laws of the covariates unchanged, so $\theta(\Gamma\mid\bpsi)$ is identified by the g-formula of Theorem~1 with the generator factors deleted, and positivity is needed only for the covariates:
\[\theta(\Gamma\mid\bpsi)=\frac{1}{|\cT|}\sum_{j\in\cT}\ \sum_{\x:\ \x_\E=\x^*}y_j\prod_{(k,i)\notin\E}h_k\big(x_{ki}\mid\bar x_{k-1,i},\bar g_{k-1,i}\big),\]
estimated by substituting $\hat h_k$:
\[\hat\theta(\Gamma\mid\bpsi)=\frac{1}{|\cT|}\sum_{j\in\cT}\ \sum_{\x:\ \x_\E=\x^*}y_j\prod_{(k,i)\notin\E}\hat h_k\big(x_{ki}\mid\bar x_{k-1,i},\bar g_{k-1,i}\big),\]
with each $g_{ki}$ computed from $\x$ on the realized $\bpsi$. When the graph generators depend on the covariates, the realized network carries information about the covariates that formed it. The conditional mean then involves the laws of the graph generators, and it cannot be estimated from one realization.

The asymptotics are those of a single network with $n\to\infty$, $K$ and the cells fixed: given the past, draws within a cell are independent. The sum over $\x$ is computed forward in $k$, by drawing each period's covariates from the fitted kernels and recomputing network values; in Sections~\ref{sec:est-brn} and~\ref{sec:est-dbrn} the networks are drawn the same way, from the fitted row or dyad kernels.

The g-formula of Theorem~1 holds under the RNFFRCISTG. When the graph generators do not depend on the covariates, $\theta(\Gamma\mid\bpsi)$, the mean given the realized network, is estimable from one realization under positivity for the covariates. This covers the NFFRCISTG, whose network is degenerate, and the FFRCISTG, whose network is degenerate and empty.

When an intervened variable is an ancestor of a later graph generator, as when a treatment changes ties in the next period, the regime changes the network, and the formula of Theorem~1 needs that generator's law at the counterfactual pasts the regime produces, for the networks it can produce there. Positivity can hold, since it is a condition on the law; but one realization shows the generator's law at one past, so the law cannot be estimated at the others. Estimating it requires further homogeneity assumptions about the process that produces the generators. Sections~\ref{sec:est-brn} and~\ref{sec:est-dbrn} give two. Section~\ref{sec:discussion} discusses what changes when only some units are observed.

\subsection{Person--place networks with joint tie formation}\label{sec:est-brn}

The row kernels are estimable from one realization, at the realized place profile. Each realization holds $|\cP|$ weights generators from $\ell_k$, and a weights generator lists ties to the fixed, finite set of places $\cQ$, of size $q=|\cQ|$, so it takes finitely many values. By exchangeability (Definition~\ref{def:ird}), the row kernel is determined by the law, given $(c_{ki},\mu_{ki})$, of the joint count profile
\[\nu_{ki}(c',s,d)=\sum_{l\in\cQ}\1\{c_{kl}=c',\ s_{k,il}=s,\ \psi_k(i,l)=d\},\]
which records how many places of each type the person is tied to: every value of the weights generator with the same joint count profile has the same probability. With $\rho_k(\nu\mid c,\mu)=P(\nu_{ki}=\nu\mid c_{ki}=c,\ \mu_{ki}=\mu)$,
\[\ell_k(\boldsymbol{\psi}\mid c,\mathbf{m})=\rho_k\big(\nu(\boldsymbol\psi,\mathbf{m})\mid c,\mu(\mathbf{m})\big)\Big/\prod_{(c',s)}\frac{\mu(c',s)!}{\prod_d\nu(c',s,d)!},\]
where the denominator counts the values of the weights generator with that joint count profile, and $\rho_k$ is estimated by pooled cell proportions,
\[\hat\rho_k(\nu\mid c,\mu)=\frac{\sum_{i\in\cP}\1\{\nu_{ki}=\nu,\ c_{ki}=c,\ \mu_{ki}=\mu\}}{\sum_{i\in\cP}\1\{c_{ki}=c,\ \mu_{ki}=\mu\}}.\]
The estimate substitutes $\hat h_k$ and the resulting $\hat\ell_k$ in Theorem~2:
\begin{align*}\hat\theta(\Gamma)&=\frac{1}{|\cT|}\sum_{j\in\cT}\ \sum_{\x,\bpsi:\ \x_\E=\x^*}y_j\prod_{(k,i)\notin\E}\hat h_k\big(x_{ki}\mid\bar x_{k-1,i},\bar g_{k-1,i}\big)\\&\qquad\times\prod_{k=1}^{K}\prod_{i\in\cP}\hat\ell_k\big(\psi_k(i,\cdot)\mid c_{ki},\mathbf{m}_{ki}\big).\end{align*}
The person summary $c_{ki}$ and the person's relationships to the places vary across people. The place summaries $(c_{kl})_{l\in\cQ}$ are the same for every person within a realization, so the row kernel is seen at the realized place profile only. Regimes on covariates of persons, including those that change the network, are estimable under positivity on the cells they produce, stated on the count profile. With $n_k(c,\mu)$ the number of people whose person summary is $c$ and whose count profile is $\mu$, and $n_k^{(\Gamma)}(c,\mu)$ the same number under $\Gamma$,
\[P\big(n_k^{(\Gamma)}(c,\mu)>0\big)>0\ \Longrightarrow\ P\big(n_k(c,\mu)>0\big)>0.\]
Within one realization, the only regimes on covariates of places that can be estimated are those that preserve the distribution of place summaries, the number of places with each summary, as when an intervention moves from one place to another whose summary is otherwise the same (Section~\ref{sec:est-positivity}); even then, each person's new cell $(c,\mu)$ must have been observed. Any other regime on covariates of places moves every person's count profile to one built on a distribution of place summaries that was not observed. The row kernel there is identified (Theorem~2), but it cannot be estimated from one realization.

Under the BRNFFRCISTG (Definition~\ref{def:brnffrcistg}), the weights generators form independently, each from the person's history and menu of places (Definition~\ref{def:rowloc}). Each person's weights generator is a copy of one row kernel, so a realization holds $|\cP|$ copies, and the row kernel is estimable when $|\cP|$ is large relative to the number of cells $(c,\mu)$, at the realized place profile.

\subsection{Person--place networks with separate tie formation}\label{sec:est-dbrn}

The dyad kernels are estimable from one realization, with ties that depend on the person, the place and their relationship. Each realization holds one dyad for every person--place pair, $|\cP|\times q$ in all, and $(c,c',s)$ takes finitely many values whatever the number of places, so
\[\lambda_k(d\mid c,c',s)=P\big(D_{k,il}=d\mid c_{ki}=c,\ c_{kl}=c',\ s_{k,il}=s\big),\]
\[\hat\lambda_k(d\mid c,c',s)=\frac{\sum_{i\in\cP}\sum_{l\in\cQ}\1\{D_{k,il}=d,\ c_{ki}=c,\ c_{kl}=c',\ s_{k,il}=s\}}{\sum_{i\in\cP}\sum_{l\in\cQ}\1\{c_{ki}=c,\ c_{kl}=c',\ s_{k,il}=s\}},\]
and the estimate substitutes both kernels in Theorem~3:
\begin{align*}\hat\theta(\Gamma)&=\frac{1}{|\cT|}\sum_{j\in\cT}\ \sum_{\x,\bpsi:\ \x_\E=\x^*}y_j\prod_{(k,i)\notin\E}\hat h_k\big(x_{ki}\mid\bar x_{k-1,i},\bar g_{k-1,i}\big)\\&\qquad\times\prod_{k=1}^{K}\prod_{i\in\cP}\prod_{l\in\cQ}\hat\lambda_k\big(d_{k,il}\mid c_{ki},c_{kl},s_{k,il}\big).\end{align*}
Because the regime replaces only the equations of the intervened variables (Definition~\ref{def:intnpsem}), it changes the inputs $(c,c',s)$ of the dyad's equation, not the equation itself. The place summary $c_{kl}$ varies across the $q$ places within a realization, so the response of ties to the places' characteristics is estimated from one network, and regimes that affect covariates of places are estimable, as they are not when a person's ties share one error (Section~\ref{sec:est-brn}). Regimes that change the network in other ways are estimable as well, under positivity on the dyad cells they produce. With $n_k(c,c',s)$ the number of dyads whose inputs are $(c,c',s)$, and $n_k^{(\Gamma)}(c,c',s)$ the same number under $\Gamma$,
\[P\big(n_k^{(\Gamma)}(c,c',s)>0\big)>0\ \Longrightarrow\ P\big(n_k(c,c',s)>0\big)>0.\]
The number of cells does not grow with $q$.

When a regime affects covariates of places, the dyadic assumptions serve instead: each person--place dyad forms from bounded summaries of the person, the place and the pair (Definition~\ref{def:dyadloc}), every dyad follows the same relational equation (Definition~\ref{def:ird}), and dyads are independent given the past (Definition~\ref{def:dbrnffrcistg}). A realization then holds $|\cP|$ copies of each person kernel $h_k$, $q$ copies of each place kernel, and $|\cP|\times q$ copies of each dyad kernel $\lambda_k$. The dyadic model is nested in the bipartite one and testable against it. It implies that, given the past, a person's ties to two places are independent, $D_{k,il}\perp D_{k,il'}$, and that each depends on the menu only through its own place, $(c_{ki},c_{kl},s_{k,il})$ and $(c_{ki},c_{kl'},s_{k,il'})$: restrictions that the row model does not impose.

\subsection{Pooling across periods}\label{sec:est-time}

The estimators of Sections~\ref{sec:est-rn}--\ref{sec:est-dbrn} pool kernels across units, and the row kernel of the BRNFFRCISTG is seen at a single place profile, $(c_{tl})_{l\in\cQ}$. Under time homogeneity (Section~\ref{sec:time}), kernels pool over units and periods,
\[\hat h_c(x\mid\mathrm{cell})=\frac{\sum_{p>L}\sum_{i}\1\{X_{p,c,i}=x,\ \mathrm{cell}_{p,c,i}=\mathrm{cell}\}}{\sum_{p>L}\sum_{i}\1\{\mathrm{cell}_{p,c,i}=\mathrm{cell}\}},\]
and the row and dyad kernels pool in the same way. Because positivity (Section~\ref{sec:id}) counts temporally equivalent variables, a cell that a regime produces in some period need only be observed in some period after the first $L$. Three consequences follow. Each cell holds up to $P-L$ times as many draws. The row kernel of the BRNFFRCISTG, seen at one place profile in each period, is seen at up to $P-L$ profiles across periods, so that regimes that affect covariates of places can be estimated (Section~\ref{sec:est-positivity}). And regimes that run for more periods than were observed can be evaluated, because the same kernels govern every period. Under the DBRNFFRCISTG, the FFRCISTG and the NFFRCISTG, time homogeneity adds draws, support across periods and horizons longer than the data, but no new regimes.

Under the RNFFRCISTG, time homogeneity makes the law of each graph generator given the array of its relational mappings, $\boldsymbol\eta_{p*}=(\eta_{p*,ij})_{i\neq j}$, the same in every period after the first $L$, $\lambda(\boldsymbol\psi\mid\mathbf{a})=P\big(\bpsi_{p*}=\boldsymbol\psi\mid\boldsymbol\eta_{p*}=\mathbf{a}\big)$, which is estimated by
\[\hat\lambda(\boldsymbol\psi\mid\mathbf{a})=\frac{\sum_{p>L}\1\{\bpsi_{p*}=\boldsymbol\psi,\ \boldsymbol\eta_{p*}=\mathbf{a}\}}{\sum_{p>L}\1\{\boldsymbol\eta_{p*}=\mathbf{a}\}}.\]
Each cell is a whole array $\mathbf{a}\in\mathcal{A}^{n(n-1)}$, where $\mathcal{A}$ is the finite range of the relational mappings, and each period in which it occurs contributes one draw of a whole network $\boldsymbol\psi\in\mathcal{W}^{n(n-1)}$, where $\mathcal{W}$ is the set of tie weights, so $\hat\lambda(\cdot\mid\mathbf{a})$ estimates a law on $\mathcal{W}^{n(n-1)}$ from the $N_P(\mathbf{a})=\sum_{p>L}\1\{\boldsymbol\eta_{p*}=\mathbf{a}\}$ periods in which $\mathbf{a}$ occurred.

The cost is the assumption that people form ties and respond to their neighbors in the same way throughout, which may fail early in an outbreak, when behavior changes fastest. Unlike single-world independence, time homogeneity can be checked: the period-specific kernels can be estimated and compared.

\subsection{Positivity in practice}\label{sec:est-positivity}

Positivity, as defined in Section~\ref{sec:id}, is a condition on the law: every cell that a regime produces must be observed with positive probability. The estimable regimes in Table~1 assume it, within one realization or, under time homogeneity, across periods. Estimation requires more: enough draws in each such cell for its pooled proportions to be stable. A cell that is observed but sparse yields an estimate that is defined but imprecise. We state, model by model, when positivity can be achieved.

\textbf{Covariate kernels, in every model.} The cell of $\X_k$ is a unit's history and history of network values. With $\mathcal{X}$ and $\mathcal{G}$ the ranges of a covariate entry and of a network value, it takes up to $(|\mathcal{X}|\,|\mathcal{G}|)^{k-1}$ values; time homogeneity with memory $L$ (Section~\ref{sec:time}) bounds this by $(|\mathcal{X}|\,|\mathcal{G}|)^{L}$. Positivity can be achieved for regimes that move units into cells that the data already populate, for instance a regime that treats a share of units close to the observed share, when treatment varied within each history. It is hardest to achieve for regimes that move network values to the ends of their range: a regime that treats every unit requires, in each cell it produces, units all of whose neighbors were treated. Such units occur when treatment was clustered, as in households or venues in which everyone was treated, and when network values are coarsely binned.

\textbf{Random networks.} When the graph generators do not depend on the covariates, the mean given the realized network (Section~\ref{sec:est-rn}) needs only the covariate kernels, and the preceding paragraph applies. For a regime that changes the network, positivity for a graph generator requires that every array of relational mappings $\mathbf{a}$ the regime produces was observed. In one realization this holds only for regimes that reproduce the realized past. Under time homogeneity it holds when each such array occurred in some period; the arrays take up to $|\mathcal{A}|^{n(n-1)}$ values, so this is achieved for very small networks or for regimes that reproduce the conditions of an observed period.

\textbf{Joint tie formation.} The row cell $(c,\mu)$ pairs the person summary with the count profile of the menu (Section~\ref{sec:est-brn}). With $\mathcal{T}$ the set of values of a pair $(c_{kl},s_{k,il})$, the count profile takes $\binom{q+|\mathcal{T}|-1}{|\mathcal{T}|-1}$ values. Positivity can be achieved for regimes on covariates of persons that move persons to person summaries and count profiles that other persons already have, for instance a regime that sets a covariate of some persons to a value held by persons with the same relationships to the places. For regimes on covariates of places, positivity in one realization requires that the regime preserve the distribution of place summaries, which every person shares. Places enter only through their summaries, so a regime that moves an intervention from one place to another whose summary is otherwise the same does so; positivity then holds if the count profiles it produces, which change for each person because persons' relationships to places differ, were observed for some persons. Under time homogeneity, a regime on covariates of places satisfies positivity when the distribution of place summaries it produces occurred in some period after the first $L$.

\textbf{Separate tie formation.} The dyad cell $(c,c',s)$ takes at most $|\mathcal{C}|\,|\mathcal{C}^{\cQ}|\,|\mathcal{S}|$ values, where $\mathcal{C}$, $\mathcal{C}^{\cQ}$ and $\mathcal{S}$ are the ranges of the person summary, the place summary and the relationship, whatever the number of places, and a realization holds $|\cP|\,q$ dyads. Positivity can be achieved for regimes on covariates of places when places with the place summary the regime produces occur in the data, among persons of each summary and relationship that the regime produces: for instance, extending a vaccination drive to more places of a kind at which drives already ran, among persons of the kinds who attended them. It cannot be achieved for a place summary that no place had, as with an intervention of a new kind, or for persons whose summaries and relationships never occurred with places of that summary.

\section{Discussion}\label{sec:discussion}

The models here extend Robins's FFRCISTG from independent units to units connected by known, random and person--place networks, with the formation of the network part of the causal process. A single principle organizes them: pooling is possible across units whose equations the model makes comparable. Exposure mappings make the equations of covariates comparable across units, and relational mappings do the same for ties. Single-world independence, through the partition it names, makes the draws within a cell independent given the past. Identification follows the g-formula in every model. Estimability depends on whether the inputs that an equation needs under the regime vary within one realization.

\textbf{The central assumption.} Single-world independence, by generator, by row or by dyad, excludes unmeasured common causes of ties and covariates, including latent homophily: unmeasured traits that shape both whom a person is tied to and the person's outcomes (Shalizi and Thomas 2011). It cannot be tested from the observed law, and Theorems~1--3 depend on it.

\textbf{Time order.} The entries of a block act at the same time, so no contagion excludes dependence among the entries of a covariate within a period. The models therefore require measurements fine enough in time that influence within a period is negligible.

\textbf{Regimes.} The regimes here are static, and their intervened variables are covariates; no regime sets a tie. The g-formulas extend to dynamic and stochastic regimes, which assign covariates from the observed past or at random, by replacing the restriction $\x_\E=\x^*$ with the regime's conditional law.

\textbf{Positivity.} Every estimability result above assumes positivity on the cells a regime produces. Section~\ref{sec:est-positivity} states, model by model, when this can be achieved: for regimes on persons that stay within the observed range; for regimes on places under joint tie formation that preserve the distribution of place summaries; for regimes on places under separate tie formation when places of that kind already received the intervention; and, under time homogeneity, for regimes that reproduce the conditions of an observed period.

\textbf{Boundedness.} Every summary takes values in a finite set that does not depend on $n$. Counts must be capped and proportions binned, a modelling choice to be justified in each application.

\textbf{Regimes on places under joint tie formation.} When a person's ties form jointly, the response of ties to the places' characteristics is observed at a single place profile, so a regime on covariates of places can be estimated from one realization only if it preserves the distribution of place summaries. Separate formation of each tie removes this limit, and time homogeneity removes it for regimes that reproduce a distribution of place summaries that occurred.

\textbf{Sampling.} A random network NPSEM is defined on a fixed set of units $\cN$, and adding a person yields a different model, so the i.i.d.\ picture of sampling, in which units are drawn one at a time from a common law, does not apply, and sampling designs for these models are work that remains. When only some units are observed and the network values of observed persons draw on unobserved ones, each sampled person's network values are mismeasured, because they draw on units outside the sample. If a reference network has been measured on the whole population, as in a health and demographic surveillance system, the problem is one of missing covariates, and the missing values can be imputed from the kernels. Without a reference network, the network must be imputed as well. Bipartiteness mitigates the problem. A person's row belongs to the person's own observational unit, so a respondent's report of the places the respondent attended measures the realized weights generator exactly. If the places' values are generated by the places themselves, the respondent's network values are then measured without error.

\textbf{Open problems.} Four problems remain: asymptotic theory and confidence intervals for $\hat\theta(\Gamma)$ as $n$ grows with the cells fixed, beyond the cell-level results of Section~\ref{sec:est}; estimation when only some units or ties are observed; asymptotics in the number of periods under time homogeneity; and application to person--place survey data such as the MPX NYC study.

A single realization of a random person--place network can support causal inference when units share the mechanisms that generate their covariates and ties. SSNAC makes this precise: each of its models states which mechanisms are shared, identifies the mean outcome under a regime by a g-formula, and shows which regimes one realization can estimate.

\section*{Acknowledgments}

The framework was introduced in Appendix~C of the MPX NYC report (Makofane 2026), and the definitions in Appendix~A served as the reference for the Instats seminar \textit{Causal Inference with Network Interference}, held December 2--3, 2026. I thank Nedghie Adrien and Julie M.~Petersen, who invited me to speak at their symposium at the Society for Epidemiologic Research mid-year meeting in January 2025, for which the name SSNAC was coined; Aaron Sarvet, Mats J.~Stensrud and Kerollos Wanis, who organized the workshop on single world intervention graphs at the Society for Epidemiologic Research meeting in Boston in June 2025, for which the causal inference framework was first articulated; Eric Tchetgen Tchetgen, who encouraged me to write down the SSNAC appendices of the MPX NYC report, and the 2024--2025 cohort of fellows at the Center for Causal Inference at the University of Pennsylvania; and John Diamond, Nicholas Diamond and Brooklyn Tshenolo Diamond-Makofane. \textit{Re leboga batsamai mmogo le rona: Lekoatsa la Khiba le Khamadi; Leshabane a Matebele, sedula mohlaka motala marega le selemo.}

\section*{Disclosure statement}

The author is the founder of Ctrl+F, LLC, which provides consulting on study design and analysis, including methods of the kind described here.

\section*{Data availability statement}

No data were analyzed in this article.

\section*{References}
\small\raggedright
\newcommand{\bibent}[1]{\par\hangindent=1.2em\hangafter=1 #1\par\vspace{0.25em}}
\setlength{\parskip}{0.1em}

\bibent{Aronow, P. M., and Samii, C. (2017), ``Estimating Average Causal Effects Under General Interference, With Application to a Social Network Experiment,'' \textit{Annals of Applied Statistics}, 11, 1912--1947.}
\bibent{Hern\'an, M. A., and Robins, J. M. (2020), \textit{Causal Inference: What If}, Boca Raton: Chapman \& Hall/CRC.}
\bibent{Hudgens, M. G., and Halloran, M. E. (2008), ``Toward Causal Inference With Interference,'' \textit{Journal of the American Statistical Association}, 103, 832--842.}
\bibent{Makofane, K. (2026), \textit{Community and Connection: A Study on Social Connection Among LGBTQ+ New Yorkers}, New York: Ctrl+F. https://mpxresponse.org. doi:10.5281/zenodo.24263493.}
\bibent{Richardson, T. S., and Robins, J. M. (2013), ``Single World Intervention Graphs (SWIGs): A Unification of the Counterfactual and Graphical Approaches to Causality,'' Working Paper 128, Center for Statistics and the Social Sciences, University of Washington.}
\bibent{Robins, J. (1986), ``A New Approach to Causal Inference in Mortality Studies With a Sustained Exposure Period: Application to Control of the Healthy Worker Survivor Effect,'' \textit{Mathematical Modelling}, 7, 1393--1512.}
\bibent{Shalizi, C. R., and Thomas, A. C. (2011), ``Homophily and Contagion Are Generically Confounded in Observational Social Network Studies,'' \textit{Sociological Methods \& Research}, 40, 211--239.}
\bibent{Tchetgen Tchetgen, E. J., Fulcher, I. R., and Shpitser, I. (2021), ``Auto-G-Computation of Causal Effects on a Network,'' \textit{Journal of the American Statistical Association}, 116, 833--844. doi:10.1080/01621459.2020.1811098.}
\bibent{Young, J. G., Hern\'an, M. A., and Robins, J. M. (2014), ``Identification, Estimation and Approximation of Risk Under Interventions That Depend on the Natural Value of Treatment Using Observational Data,'' \textit{Epidemiologic Methods}, 3, 1--19.}
\normalsize

\clearpage
\section*{Appendix A. Definitions}
This appendix states every definition in full, in the order in which the models are built: the causal models (A.1), classical causal inference (A.2), known networks (A.3), random networks (A.4), person--place networks (A.5), and time homogeneity (A.6).

\subsection*{A.1\quad Causal models}

\begin{definition}{Random variable}\label{def:rv}
A measurable function $V:\Omega\to\Rg(V)$ on a probability space $(\Omega,\mathcal{A},P)$: a quantity $V(\omega)$ that takes a value for each element $\omega$ of the sample space and whose behaviour is described by the (unknown) law $P$. Its values may be scalars, vectors or matrices.
\end{definition}

\begin{definition}{Statistical model}\label{def:statmodel}
A collection of probability distributions $\mathbb{M}$ on the range of a vector of random variables $\V$, indexed by a parameter $\theta$, each of which may describe the behaviour of $\V$:
\[\mathbb{M}=\{P_\theta:\theta\in\Theta\}.\]
\end{definition}

\begin{definition}{Directed acyclic graph}\label{def:dag}
A graph $\cG$ whose nodes represent the random variables $\V$ and whose directed edges, written $X\to Y$, form no cycles: no sequence of edges leads from a variable back to itself.

$X$ is a parent of $Y$ if $\cG$ has an edge $X\to Y$; the set of parents of $Y$ is written $\Pa(Y)$. The ancestors of $Y$ are its parents, their parents, and so on.

A topological order of $\cG$ is an ordering $V_1,\dots,V_m$ of $\V$ in which every parent precedes its children,
\[\Pa(V_j)\subseteq\{V_1,\dots,V_{j-1}\}\quad\text{for every } j.\]
Topological orders are not unique, and they need not be chronological.
\end{definition}

\begin{definition}{Non-parametric structural equation model [NPSEM]}\label{def:npsem}
A statistical model defined relative to a directed acyclic graph $\cG$ on $\V$. Each random variable $V$ is returned by a deterministic function $f_V$, called a structural equation, of its parents $\Pa(V)$ in $\cG$ and an error term $U_V$:
\[V=f_V\big(\Pa(V),U_V\big),\qquad V\in\V.\]
The parameter is the set of structural equations together with $P_\U$, the joint law of the error terms $\U=(U_V)_{V\in\V}$:
\[\theta=\big(\{f_V\}_{V\in\V},\,P_\U\big).\]
The NPSEM itself places no restriction on $P_\U$; in particular, the error terms need not be independent.

Written in a topological order of $\cG$, each variable is a function of variables that precede it:
\[V_j=f_{V_j}\big(\Pa(V_j),U_{V_j}\big),\qquad \Pa(V_j)\subseteq\{V_1,\dots,V_{j-1}\}.\]
\end{definition}

\begin{definition}{Observational unit}\label{def:unit}
A sub-vector $\cO_i$, $i\in\cN$, of the random variables $\V$ such that
\[\cO_i\subset\V,\qquad \cO_i\cap\cO_j=\emptyset,\quad i\neq j.\]
Except in a random network NPSEM (Definition~\ref{def:rnnpsem}), where $\V$ also contains relational variables, which belong to no unit, the units exhaust $\V$: $\V=\bigcup_{i\in\cN}\cO_i$.
\end{definition}

\begin{definition}{Equivalence}\label{def:equiv}
Two random variables are equivalent if they belong to different observational units but represent the same construct:
\[X_i\sim X_j\iff X_i\in\cO_i,\ X_j\in\cO_j,\ X_i\text{ and }X_j\text{ represent the same construct},\ i\neq j.\]
A unit carries at most one variable of each construct. Extended to hold between a variable and itself, $\sim$ is an equivalence relation.
\end{definition}

\begin{definition}{Covariate}\label{def:covariate}
The vector $\X_k$ of all mutually equivalent variables, an equivalence class of $\sim$. Writing $X_{ki}$ for the $k$th construct on the $i$th observational unit, the covariate $\X_k$ is the vector of the $X_{ki}$, ordered by unit, and $\V$ can be stated as the matrix of its covariates:
\[\X_k=\big(X_{k1},\dots,X_{kn}\big)^{T},\qquad \V=\big(\X_1,\dots,\X_K\big).\]
For scalar constructs, $\X_k\in\R^n$ and $\V\in\R^{n\times K}$. When units fall into classes carrying different constructs, $\V$ is one such matrix per class, and its entries may be vectors.
\end{definition}

\begin{definition}{Block}\label{def:block}
A block is a covariate (Definition~\ref{def:covariate}). We fix a topological order of $\V$ in which the entries of each block are consecutive. Graph generators are blocks too (Definition~\ref{def:rnnpsem}). Blocks govern the order of the variables and which variables act at the same time.
\end{definition}

\begin{definition}{Exposure mapping}\label{def:exposure}
Write $\bpsi_{<ki}$ for the relational variables that precede $X_{ki}$. An exposure mapping is a function
\[g_{ik}:\Rg(\X_1)\times\dots\times\Rg(\X_{k-1})\times\Rg(\X_{k,<i})\times\Rg(\bpsi_{<ki})\to\R^{m_k}\]
that selects and transforms the parents of $X_{ki}$ from the variables that precede it, so that its structural equation reads them only through $g_{ik}$:
\[X_{ki}=f_{X_{ki}}\big(g_{ik}(\X_1,\dots,\X_{k-1},\X_{k,<i},\bpsi_{<ki}),\,U_{X_{ki}}\big),\]
where $\X_1,\dots,\X_{k-1}$ are the covariates that precede $X_{ki}$, $\X_{k,<i}$ the elements of its own covariate that precede it, and $\bpsi_{<ki}$ the relational variables that precede it.
\end{definition}

\begin{definition}{Intervention equation}\label{def:interveq}
A deterministic function $h_{X_{ki}}$ that returns a value in the range of the random variable $X_{ki}$ from the covariates preceding it in a topological order of the NPSEM, the elements of its own covariate that precede it, and the relational variables $\bpsi_{<ki}$ that precede it (Definition~\ref{def:exposure}):
\[h_{X_{ki}}:\Rg(\X_1)\times\dots\times\Rg(\X_{k-1})\times\Rg(\X_{k,<i})\times\Rg(\bpsi_{<ki})\to\Rg(X_{ki}).\]
The arguments are measured variables; the error term $U_{X_{ki}}$ is not among them.
\end{definition}

\begin{definition}{Intervention regime}\label{def:regime}
A set of intervention equations defined on a set of covariate entries $\E\subseteq\bigcup_{k}\X_k$:
\[\Gamma=\{h_V\}_{V\in\E}.\]
The variables in $\E$ are the intervened variables. The regime is static if every $h_V$ is constant, and dynamic otherwise.
\end{definition}

\begin{definition}{Interventional NPSEM}\label{def:intnpsem}
The NPSEM obtained from an NPSEM $\M$ with structural equations $\{f_V:V\in\V\}$ by replacing the structural equations of the variables in $\E$ with the intervention equations of intervention regime $\Gamma$:
\[\M^{(\Gamma)}=\{f_V^{(\Gamma)}:V\in\V\},\qquad f_V^{(\Gamma)}=\begin{cases}h_V&\text{if }V\in\E,\\ f_V&\text{otherwise.}\end{cases}\]
Every equation outside $\E$ is unchanged.
\end{definition}

\begin{definition}{Causal model}\label{def:causal}
A causal model $\mathcal{C}$ of an NPSEM $\M$ under a regime $\Gamma$ models the vector $\big(\V,\V^{(\Gamma)}\big)$. It is the pair $\mathcal{C}=\big(\M,\M^{(\Gamma)}\big)$ of $\M$ and its interventional NPSEM, with the error terms held equal: $U_V^{(\Gamma)}=U_V$ for all $V\in\V$. The entries $\V$ are the observational variables. The entries $\V^{(\Gamma)}$ are the counterfactual variables, obtained by sequential substitution: in a topological order,
\[V^{(\Gamma)}=f^{(\Gamma)}_V\big(\Pa(V)^{(\Gamma)},U_V\big).\]
For $V\in\E$, $V^{(\Gamma)}$ is the value its intervention equation assigns, and its natural value under $\Gamma$ is $f_V\big(\Pa(V)^{(\Gamma)},U_V\big)$, the value it would have taken had its own equation not been replaced (Young et al.\ 2014). Because the errors are held equal, the counterfactual variables agree with the observational ones wherever the regime agrees with what was observed: on the event that every $V\in\E$ equals the value $h_V$ returns from the observed variables, $\V^{(\Gamma)}=\V$. This is consistency.
\end{definition}

\begin{definition}{One-step-ahead counterfactual}\label{def:osa}
In a causal model $\mathcal{C}=\big(\M,\M^{(\Gamma)}\big)$, let $\mathbf{W}\subseteq\V$ be a set of variables, none of which is a parent of another, with parents $\Pa(\mathbf{W})=\bigcup_{V\in\mathbf{W}}\Pa(V)$. For a value $\pa$ of $\Pa(\mathbf{W})$, the one-step-ahead counterfactual of $\mathbf{W}$ is
\[\mathbf{W}^{(\pa)}=\big(f_V(\pa_V,U_V)\big)_{V\in\mathbf{W}},\]
where $\pa_V$ is the part of $\pa$ that gives the parents of $V$. For a single variable, $V^{(\pa)}=f_V(\pa,U_V)$. On the event $\{\Pa(\mathbf{W})=\pa\}$, $\mathbf{W}=\mathbf{W}^{(\pa)}$, because each $V=f_V\big(\Pa(V),U_V\big)$.
\end{definition}

\begin{definition}{Single-world independence}\label{def:swi}
An NPSEM $\M$ satisfies single-world independence with respect to a partition $\mathscr{V}$ of $\V$ if, for every $\mathbf{v}$ in the range of $\V$, the one-step-ahead counterfactuals (Definition~\ref{def:osa})
\[\big\{\mathbf{W}^{(\pa_{\mathbf{W}}(\mathbf{v}))}:\mathbf{W}\in\mathscr{V}\big\}\]
are mutually independent, where $\pa_{\mathbf{W}}(\mathbf{v})$ is the value in $\mathbf{v}$ of the parents of $\mathbf{W}$. The elements of $\mathscr{V}$ are its single variables.
\end{definition}

\subsection*{A.2\quad Classical causal inference}

\begin{definition}{No contagion}\label{def:nocontagion}
No entry of a block (Definition~\ref{def:block}) is a parent of another entry of the same block. For a covariate, no variable in a given observational unit is a parent of an equivalent variable in another unit:
\[X\notin\Pa(X')\qquad\forall\ X\sim X',\ X\in\cO_i,\ X'\in\cO_j,\ i\neq j.\]
For a graph generator (Definition~\ref{def:rnnpsem}), no tie is a parent of another tie of the same generator:
\[\psi_t(i,j)\notin\Pa\big(\psi_t(i',j')\big)\qquad\text{for all distinct ties of the same }\bpsi_t.\]
The entries of each block act at the same time; any dependence among them arises through their error terms.
\end{definition}

\begin{definition}{No interference}\label{def:nointerference}
No variable in a given observational unit is a parent of a non-equivalent variable in another unit:
\[X\notin\Pa(Y)\qquad\forall\ X\in\cO_i,\ Y\in\cO_j,\ X\not\sim Y,\ i\neq j.\]
\end{definition}

\begin{definition}{Identical structural distributions}\label{def:isd}
Equivalent variables have identical structural equations and identically distributed error terms. For each covariate $\X_k$ there is one function $f_k$ with
\[X_{ki}=f_k\big(g_{ik}(\cdot),U_{X_{ki}}\big)\ \text{ for every } i,\qquad X_{ki}\sim X_{kj}\ \Rightarrow\ U_{X_{ki}}\eqd U_{X_{kj}},\]
where $g_{ik}$ and $g_{jk}$ return the same quantities for units $i$ and $j$.
\end{definition}

\begin{definition}{FFRCISTG model}\label{def:ffrcistg}
A finest fully randomized causally interpretable structured tree graph (FFRCISTG) is a causal model $\mathcal{C}=(\M,\M^{(\Gamma)})$ of an NPSEM $\M$, where $\M$ satisfies (1) no contagion, (2) no interference, (3) identical structural distributions, and (4) single-world independence with respect to the partition into singletons.
\end{definition}

\subsection*{A.3\quad Known networks}

\begin{definition}{Network graph}\label{def:graph}
An ordered pair $\cG=(\cN,\psi)$ with node set $\cN$, whose elements represent observational units, and adjacency function $\psi$, which represents potential causal influence between observational units. The network is directed: the adjacency function assigns a nonnegative weight $\psi(i,j)$ to each ordered pair of distinct observational units, the weight of $j$'s influence on $i$, and $\psi(i,j)$ need not equal $\psi(j,i)$.
\[\cG=(\cN,\psi),\qquad \psi:\cN\times\cN\to\R_{\ge0},\qquad \psi(i,i)=0.\]
$j$ influences $i$ if and only if $\psi(i,j)>0$.

The neighborhood of an observational unit $i\in\cN$ is the set of units that influence it:
\[\cN_i=\{j\in\cN:\psi(i,j)>0\}.\]
The network weights $\bPsi_i$ of unit $i$ are the $i$th row of the adjacency matrix, the weights of every unit's influence on $i$, with $n=|\cN|$:
\[\bPsi_i=[\psi(i,1),\dots,\psi(i,n)]^T.\]
For a covariate $\X$, the neighbor values $\X_{\cN_i}$ are the entries of $\X$ belonging to the neighborhood of $i$, in the order of their indices:
\[\X_{\cN_i}=\big(X_j\big)_{j\in\cN_i}.\]
\end{definition}

\begin{definition}{Separability}\label{def:separability}
An exposure mapping $g_{ik}$ is separable with respect to a graph set $\cH=\{\cG_1,\dots,\cG_T\}$ if it can be written as unit $i$'s own value for each preceding covariate, alongside summaries of the preceding covariates on graphs in $\cH$:
\[g_{ik}=\Big[\underbrace{X_{1i},\dots,X_{k-1,i}}_{\in\,\R^{k-1}},\ \underbrace{\big(g^{(s)}_{ti}(\X_t,\bpsi_s)\big)_{t<k,\ s\in S_t}}_{\text{each}\,\in\,\R}\Big]^T,\]
where $X_{ti}\in\cO_i$ is unit $i$'s own entry of covariate $\X_t$, $S_t\subseteq\{1,\dots,T\}$ names the graphs on which $\X_t$ is summarized, and each $g^{(s)}_{ti}:\Rg(\X_t)\times\Rg(\bpsi_s)\to\R$, called a component function of $g_{ik}$, summarizes covariate $\X_t$ on graph $\cG_s=(\cN,\psi_s)$ (Definition~\ref{def:posinv}). The value $g^{(s)}_{ti}$ is the network value of unit $i$ for $\X_t$ on $\cG_s$.
\end{definition}

\begin{definition}{Positional invariance}\label{def:posinv}
A component function $g^{(s)}_{ti}$ is positionally invariant with respect to its graph $\cG_s=(\cN,\psi_s)$ if it (a) depends only on the neighbor values $\X_{\cN^{(s)}_i}$ and the network weights $\bPsi^{(s)}_i$ of unit $i$ in $\cG_s$, where $\cN^{(s)}_i=\{j:\psi_s(i,j)>0\}$ is its neighborhood in $\cG_s$, and (b) is unchanged by a permutation of those values together with the same permutation of the network weights: for all $\X,\X'\in\Rg(\X_t)$, all units $i,j$ and every permutation matrix $M$,
\[\X_{\cN^{(s)}_i}=M\X'_{\cN^{(s)}_j},\quad \bPsi^{(s)}_{i,\cN^{(s)}_i}=M\bPsi^{(s)}_{j,\cN^{(s)}_j}\ \Rightarrow\ g^{(s)}_{ti}(\X)=g^{(s)}_{tj}(\X'),\]
where $\bPsi^{(s)}_{i,\cN^{(s)}_i}$ is $\bPsi^{(s)}_i$ restricted to the neighborhood of $i$. Equivalently, there is a single function $\gamma_{ts}$, the summary function, of finite multisets of (value, weight) pairs such that, for every unit $i$,
\[g^{(s)}_{ti}(\X)=\gamma_{ts}\big(\ms{(X_j,\psi_s(i,j)):j\in\cN^{(s)}_i}\big).\]

An exposure mapping is positionally invariant with respect to a graph set $\cH$ if it is separable with respect to $\cH$ and each component function is positionally invariant with respect to its graph.
\end{definition}

\begin{definition}{Boundedness}\label{def:bounded}
A component function is bounded if it takes values in a finite set that does not depend on $n$: there is a finite $D$ such that $g^{(s)}_{ti}\in D$ for every unit, every value of its arguments and every $n$. An exposure mapping is bounded if it is separable and all its component functions are bounded.
\end{definition}

\begin{definition}{Homogeneous network interference}\label{def:hni}
An exposure mapping exhibits homogeneous network interference with respect to a graph set $\cH$ if it is separable with positionally invariant and bounded component functions with respect to $\cH$. An NPSEM satisfies homogeneous network interference if all its exposure mappings do.
\end{definition}

\begin{definition}{NFFRCISTG model}\label{def:nffrcistg}
A network finest fully randomized causally interpretable structured tree graph (NFFRCISTG) is a causal model $\mathcal{C}=(\M,\M^{(\Gamma)})$ of an NPSEM $\M$, where $\M$ satisfies (1) no contagion, (2) homogeneous network interference with respect to some graph set $\cH$, (3) identical structural distributions, and (4) single-world independence with respect to the partition into singletons.
\end{definition}

\subsection*{A.4\quad Random networks}

\begin{definition}{Random network NPSEM [RNNPSEM]}\label{def:rnnpsem}
An RNNPSEM is an NPSEM whose equations are of two kinds. Structural equations represent constructs measured on each observational unit; relational equations represent the causal processes linking constructs across observational units. A typical equation of each kind is
\[X_{ki}=f_{X_{ki}}\big(\Pa(X_{ki}),U_{X_{ki}}\big),\quad X_{ki}\in\cO_i;\qquad \psi_t(i,j)=f_{\psi_t ij}\big(\Pa(\psi_t(i,j)),U_{\psi_t ij}\big),\quad i\neq j.\]
A graph generator is the matrix of relational variables, one for each ordered pair of distinct nodes, that gives the entries of a random network graph:
\[\bpsi_t=\begin{bmatrix}0&\psi_t(1,2)&\cdots&\psi_t(1,n)\\ \psi_t(2,1)&0&\cdots&\psi_t(2,n)\\ \vdots&\vdots&\ddots&\vdots\\ \psi_t(n,1)&\psi_t(n,2)&\cdots&0\end{bmatrix}.\]
The diagonal is fixed at zero and is not a variable. Its $i$th row is the vector of network weights $\bPsi_{ti}$ of unit $i$. When there are several, for example over time, they are written $\bpsi_1,\dots,\bpsi_T$, and each is a block (Definition~\ref{def:block}): its entries are consecutive in the topological order. The random variables of an RNNPSEM are the observational units together with the relational variables:
\[\V=\Big[\bigcup_{i\in\cN}\cO_i\Big]\cup\Big[\bigcup_{t=1}^{T}\ \bigcup_{i,j\in\cN,\,i\neq j}\psi_t(i,j)\Big].\]
\end{definition}

\begin{definition}{Relational mapping}\label{def:relmap}
Let $\X_{<t}$ and $\bpsi_{<t}$ be the covariates and graph generators that precede $\bpsi_t$. A relational mapping is a function
\[\eta_{t,ij}:\Rg(\X_{<t})\times\Rg(\bpsi_{<t})\to\R^{m_t}\]
that selects and transforms the parents of the tie $\psi_t(i,j)$ from the variables that precede it, so that its relational equation reads them only through $\eta_{t,ij}$:
\[\psi_t(i,j)=f_{\psi_t ij}\big(\eta_{t,ij}(\X_{<t},\bpsi_{<t}),\,U_{\psi_t ij}\big).\]
\end{definition}

\begin{definition}{Homogeneous random network interference}\label{def:hrni}
An exposure mapping in an RNNPSEM exhibits homogeneous random network interference if it exhibits homogeneous network interference (Definition~\ref{def:hni}) with respect to the graph set $\cH=\{\bpsi_1,\dots,\bpsi_T\}$ of the model's graph generators. An RNNPSEM exhibits homogeneous random network interference if all the exposure mappings in the structural equations of its covariates do.
\end{definition}

\begin{definition}{RNFFRCISTG model}\label{def:rnffrcistg}
A random network finest fully randomized causally interpretable structured tree graph (RNFFRCISTG) is a causal model $\mathcal{C}=(\M,\M^{(\Gamma)})$ of an RNNPSEM $\M$, where $\M$ satisfies (1) no contagion, (2) homogeneous random network interference, (3) identical structural distributions, and (4) single-world independence with respect to the partition $\mathscr{V}$ in which each graph generator is one element and each covariate entry is its own.
\end{definition}

\subsection*{A.5\quad Person--place networks}

\begin{definition}{Bipartite random network NPSEM [BRNNPSEM]}\label{def:brnnpsem}
An RNNPSEM that represents a causal system with two classes of observational unit, $\cP$ and $\cQ$, for example people and places, and edges only between classes: its structural equations fall into two groups, one for each class, and its graph generators produce undirected bipartite graphs, with ties only between units of distinct classes:
\[\psi_t(i,j)>0\Rightarrow i\text{ and }j\text{ are in distinct classes}.\]
The adjacency matrix is therefore determined by the rows of the units in $\cP$. For each graph generator, the network weights of a unit $i\in\cP$ form a vector, $\bPsi_{ti}=[\psi_t(i,l)]_{l\in\cQ}\in\R^{|\cQ|}$, treated as one variable of its unit. We call $\bPsi_{ti}$ the weights generator of unit $i$ for $\bpsi_t$. Its entries remain relational variables, now belonging to a unit. Its equation is a structural equation of unit $i$: the relational equations of the BRNNPSEM become structural equations of the units in $\cP$:
\[\bPsi_{ti}\in\cO_i,\qquad \V=\bigcup_{i\in\cN}\cO_i.\]
The weights generators of $\bpsi_t$ are mutually equivalent, so together they form a covariate, and hence a block.
\end{definition}

\begin{definition}{Relational summaries}\label{def:relsum}
Let $\bpsi_t$ be a bipartite graph generator with persons $\cP$ and places $\cQ$, with $q=|\cQ|$ fixed. For a unit $u$, write $\X_{<t,u}$ for its entries of the covariates that precede $\bpsi_t$, and $g_{<t,u}$ for its network values for them. The relational summaries of $\bpsi_t$ are the summaries of the person, of the place, and of the pair:
\[c_{ti}=\kappa_t\big(\X_{<t,i},g_{<t,i}\big),\qquad c_{tl}=\kappa^{\cQ}_t\big(\X_{<t,l},g_{<t,l}\big),\qquad s_{t,il}=\sigma_t\big((\psi_{t'}(i,l))_{t'<t}\big),\qquad i\in\cP,\ l\in\cQ,\]
where $\kappa_t$, $\kappa^{\cQ}_t$ and $\sigma_t$ are the same for every person, every place and every pair, and take values in finite sets that do not depend on $n$. The menu of person $i$ pairs each place's summary with the person's relationship to that place:
\[\mathbf{m}_{ti}=\big((c_{tl},\,s_{t,il})\big)_{l\in\cQ}.\]
\end{definition}

\begin{definition}{Row locality}\label{def:rowloc}
The relational mappings of a bipartite graph generator satisfy row locality if the decision about each place reads the person, that place, the pair, and the rest of the person's menu as a multiset:
\[\eta_{t,il}=\big[\,c_{ti},\ \ c_{tl},\ s_{t,il},\ \ \ms{(c_{tl'},\,s_{t,il'}):l'\neq l}\,\big],\qquad i\in\cP,\ l\in\cQ.\]
The weights generator of person $i$ then reads the rest of the system only through the person summary and the menu,
\[\bPsi_{ti}=f_{\bPsi_{ti}}\big(c_{ti},\mathbf{m}_{ti},\mathbf{U}_{ti}\big),\qquad \mathbf{U}_{ti}=\big(U_{\psi_t il}\big)_{l\in\cQ},\]
where $f_{\bPsi_{ti}}$ collects the relational equations of its ties.
\end{definition}

\begin{definition}{Identical relational distributions}\label{def:ird}
A bipartite graph generator has identical relational distributions by rows if every tie has the same relational equation, $f_{\psi_t il}=f_{\psi,t}$ for all $i\in\cP$ and $l\in\cQ$, and the error vectors of the weights generators are identically distributed across persons and exchangeable across places:
\[\mathbf{U}_{ti}\eqd\mathbf{U}_{ti'},\qquad \pi\mathbf{U}_{ti}\eqd\mathbf{U}_{ti}\qquad\text{for all } i,i'\in\cP\text{ and every permutation }\pi\text{ of }\cQ.\]
The weights generators then share one equation, $f_{\bPsi_{ti}}=f_{\bPsi,t}$ for all $i\in\cP$. The count profile of the menu is
\[\mu_{ti}(c',s)=\sum_{l\in\cQ}\1\{c_{tl}=c',\ s_{t,il}=s\},\]
the number of places that carry each pair of place summary and relationship with the person.
It has identical relational distributions by dyads if every tie has the same relational equation, $f_{\psi_t il}=f_{\psi,t}$ for all $i\in\cP$ and $l\in\cQ$, and the errors of the ties are identically distributed:
\[U_{\psi_t il}\eqd U_{\psi_t i'l'}\qquad\text{for all } i,i'\in\cP,\ l,l'\in\cQ.\]
\end{definition}

\begin{definition}{BRNFFRCISTG model}\label{def:brnffrcistg}
A bipartite random network finest fully randomized causally interpretable structured tree graph (BRNFFRCISTG) is a causal model $\mathcal{C}=(\M,\M^{(\Gamma)})$ of a BRNNPSEM $\M$ whose graph generators satisfy row locality and identical relational distributions by rows, and which satisfies the conditions of an RNFFRCISTG, except for single-world independence, which holds with respect to the partition in which each weights generator is one element and each other covariate entry is its own. The ties of a weights generator share its error $\mathbf{U}_{ti}$, so a person's decisions about different places may be made jointly: how many places to attend, and which instead of which.
\end{definition}

\begin{definition}{Dyad locality}\label{def:dyadloc}
The relational mappings of a bipartite graph generator satisfy dyad locality if the decision about each place reads only the person, that place and the pair:
\[\eta_{t,il}=\big[\,c_{ti},\ c_{tl},\ s_{t,il}\,\big],\qquad i\in\cP,\ l\in\cQ.\]
Dyad locality is row locality (Definition~\ref{def:rowloc}) with the other places dropped.
\end{definition}

\begin{definition}{Dyad}\label{def:dyad}
In a bipartite graph generator $\bpsi_t$ with persons $\cP$ and places $\cQ$, the dyad of a person $i\in\cP$ and a place $l\in\cQ$ is their relational variable, taken as a single variable:
\[D_{t,il}=\psi_t(i,l),\qquad i\in\cP,\ l\in\cQ.\]
A person's weights generator $\bPsi_{ti}$ is the collection of their dyads, $(D_{t,il})_{l\in\cQ}$.
\end{definition}

\begin{definition}{Dyadic bipartite random network NPSEM [DBRNNPSEM]}\label{def:dbrnnpsem}
A BRNNPSEM whose graph generators satisfy dyad locality and identical relational distributions by dyads. Each relational equation is then the equation of a person--place dyad, with finitely many inputs and the same form for every dyad.
\end{definition}

\begin{definition}{DBRNFFRCISTG model}\label{def:dbrnffrcistg}
A dyadic bipartite random network finest fully randomized causally interpretable structured tree graph (DBRNFFRCISTG) is a causal model $\mathcal{C}=(\M,\M^{(\Gamma)})$ of a DBRNNPSEM $\M$ that satisfies the conditions of a BRNFFRCISTG, except for single-world independence, which holds with respect to the partition into singletons, each dyad its own element. The one-step-ahead counterfactuals of the dyads are mutually independent, and independent of those of the other variables. Dyad locality implies row locality, identical relational distributions by dyads imply them by rows, and the partition into dyads refines the partition into weights generators. Every DBRNFFRCISTG is therefore a BRNFFRCISTG, in which a person's decisions about different places are made separately.
\end{definition}

\subsection*{A.6\quad Time homogeneity}

\begin{definition}{Temporal equivalence}\label{def:temporal}
Let the blocks be grouped into periods $p=1,\dots,P$, each holding one or more graph generators and covariates $\X_{p,1},\dots,\X_{p,C}$, one for each of $C$ constructs. Write $\bpsi_p$ for the collection of graph generators of period $p$, $\bpsi_{p*}$ for any one of them, and $X_{p,c,i}$ for construct $c$ of unit $i$ in period $p$. Two variables are temporally equivalent if they represent the same construct in different periods:
\[X_{p,c,i}\approx X_{p',c,j},\qquad p\neq p'.\]
\end{definition}

\begin{definition}{Time homogeneity}\label{def:timehom}
Let $L\ge1$ be fixed. For $p>L$, write $H^{(L)}_{p,c,i}$ for unit $i$'s own values and network values in periods $p-L,\dots,p$ that precede $X_{p,c,i}$. A model is time-homogeneous with memory $L$ if, for every $p>L$:
\begin{enumerate}
\item each construct has one structural equation, read through a bounded summary $\kappa_c$ that is the same in every period, with errors identically distributed across units and periods:
\[X_{p,c,i}=f_c\big(\kappa_c(H^{(L)}_{p,c,i}),\,U_{p,c,i}\big),\qquad U_{p,c,i}\eqd U_{p',c,j}\quad\text{for all } p,p'>L,\ i,j;\]
\item each graph generator $\bpsi_{p*}$ has relational mappings $\eta_{p,ij}$ (Definition~\ref{def:relmap}) that read only periods $p-L,\dots,p-1$, take values in a finite set $\mathcal{A}$ that does not depend on $n$, and are the same functions in every period; its relational equations are the same in every period, $f_{\psi_{p*} ij}=f_{\psi_{p'*}ij}$; and its errors are identically distributed across periods, by generator, by rows or by dyads as the model groups its ties: by generator, $\mathbf{U}_{\bpsi_{p*}}\eqd\mathbf{U}_{\bpsi_{p'*}}$, where $\mathbf{U}_{\bpsi_{p*}}=(U_{\psi_{p*} ij})_{i\neq j}$; by rows, $\mathbf{U}_{pi}\eqd\mathbf{U}_{p'i'}$; or by dyads, $U_{\psi_{p*} il}\eqd U_{\psi_{p'*}i'l'}$. In the bipartite models the relational mappings are built from the relational summaries (Definition~\ref{def:relsum}), computed by functions $\kappa$, $\kappa^{\cQ}$ and $\sigma$ that are the same in every period.
\end{enumerate}
\end{definition}

\end{document}